\documentclass[a4paper,11pt]{article}
\pdfoutput=1
\usepackage{jheppub}

\usepackage{amsmath,amssymb,amsthm,mathtools}
\usepackage{booktabs,array}
\usepackage{enumitem}
\usepackage{xcolor}
\usepackage{tikz}
\usepackage{float}
\usetikzlibrary{arrows.meta,decorations.pathmorphing}
\usepackage[nameinlink,noabbrev,capitalise]{cleveref}
\hypersetup{pdftitle={An Enriques Orbifold of the GTVW K3 Model from odd Z4 codes},
 pdfauthor={Rajae Sammani and Abdellah Sebbar}}

\theoremstyle{plain}
\newtheorem{theorem}{Theorem}[section]
\newtheorem{proposition}[theorem]{Proposition}

\theoremstyle{remark}

\newtheorem{example}[theorem]{Example}
\numberwithin{equation}{section}

\newcommand{\Z}{\mathbb Z}
\newcommand{\F}{\mathbb F}
\newcommand{\R}{\mathbb R}
\newcommand{\C}{\mathcal C}
\newcommand{\B}{\mathcal B}
\newcommand{\HH}{\mathcal H}
\newcommand{\Lam}{\Lambda}
\newcommand{\su}{\mathfrak{su}}
\newcommand{\NS}{\mathrm{NS}}
\newcommand{\Ra}{\mathrm{R}}
\newcommand{\w}[1]{\mathtt{#1}}
\newcommand{\cl}[2]{#1|#2}
\newcommand{\cO}{\mathcal O}

\newcommand{\Kum}{\operatorname{Km}}

\title{\vspace*{1cm} An Enriques Orbifold of the GTVW K3 Model \\ from odd $\mathbb Z_4$ codes}

\author{Rajae Sammani and Abdellah Sebbar}
\affiliation{Department of Mathematics and Statistics, University of Ottawa,\\
150 Louis-Pasteur Private, Ottawa, ON K1N 6N5, Canada}
\emailAdd{rsammani@uottawa.ca}
\emailAdd{asebbar@uottawa.ca}

\abstract{We study fermionic conformal field theories obtained by gluing $A_3$ blocks with odd
self-dual $\Z_4$ codes. The code determines the Ramond shift and gives finite sums for the
four spin-structure partition functions. Each odd code determines two even neighbours
related by a $\Z_2$ gauging. For two blocks the construction yields nine inequivalent spin
theories at $c=\bar c=6$. At the standard positive form, a given chirality admits an $N=1$
supercurrent for its full stress tensor precisely when the supports of its weight-$3/2$
fields form a perfect matching of the blocks. A perfect matching gives a chiral $N=2$
structure, and matchings in both chiralities give $N=(2,2)$. Exactly two of the nine
theories have $N=(2,2)$ supersymmetry. One is the Gaberdiel-Taormina-Volpato-Wendland
(GTVW) K3 model. We give a split-$\Z_4$ realization of this model and an explicit local
Clifford rotation taking the Harvey-Moore hexacode state to its supercurrent state, up to
phase. The other theory is its orbifold by a specified hexacode involution. From the action
on the integral Ramond charge lattice we identify the orbifold, in the four-plane
description of K3 sigma models, with a rational point of the Enriques sigma model obtained
from $\Kum(\mathsf E_i\times\mathsf E_i)$, where $\mathsf E_i=\mathbb C/(\Z+i\Z)$.}

\keywords{Code CFT, Fermionic CFT, Narain CFT, Spin structure, N=(2,2) superconformal symmetry, K3 sigma model, Enriques surface.}

\begin{document}
\maketitle

\section{Introduction}\label{sec:intro}

Error-correcting codes and lattices have been related since the construction of the Leech
lattice from the binary Golay code \cite{CS99}. A self-dual code gives a unimodular lattice,
and a unimodular lattice gives a conformal field theory. For chiral theories, this chain was developed by Dolan, Goddard and Montague \cite{DGM96}. For
non-chiral theories, the relevant lattices are the even self-dual lattices of signature
$(n,n)$ that describe toroidal compactifications \cite{Narain86}.

Dymarsky and Shapere turned this into a systematic dictionary between quantum stabilizer codes
and Narain CFTs \cite{DS21}. The dictionary has since been extended to nonbinary and qudit
codes \cite{Alam23}, to codes over finite fields \cite{KY23}, and to algebraic lattice constructions that unify
these correspondences \cite{MO25,SS26}. Code CFTs are finite ensembles, and they have become a
testing ground for ensemble holography, in which averages over Narain theories are dual to abelian
Chern-Simons theories in three dimensions \cite{MW20,AJCHT21,ADS23,Dymarsky}.

One can also build fermionic CFTs by considering odd lattices. Kawabata and Yahagi constructed fermionic CFTs
from classical codes over finite fields \cite{KY23}. Kawabata, Nishioka and Okuda related
bosonic and fermionic code CFTs by gauging a non-anomalous $\Z_2$ \cite{KNO24}, the code
version of the bosonization web of 2D theories \cite{GK16,KTT19}; see also
\cite{AKN} for subsystem codes. Supersymmetry is rarer. In \cite{KNO23}, the same authors
constructed supersymmetric CFTs from quantum stabilizer codes and found the
Gaberdiel-Taormina-Volpato-Wendland (GTVW) K3 model among them. Elliptic genera of code
CFTs were computed in \cite{KY24}.

The elliptic genus of K3 \cite{EOTY89} decomposes into
$N=4$ characters whose multiplicities are sums of dimensions of representations of the
Mathieu group $\mathbb M_{24}$ \cite{EOT11}. Gaberdiel, Hohenegger and Volpato showed that the symmetries
of any K3 sigma model preserving $N=(4,4)$ and spectral flow form a subgroup of the Conway
group $Co_0$ that fixes a 4D subspace of the Leech lattice \cite{GHV}, building
on the description of the moduli space by such four-planes \cite{AM94}. The GTVW model is
the $\Z_2$ orbifold of the $D_4$-torus model, with symmetry group $\Z_2^8{:}\mathbb M_{20}$
\cite{GTVW14}. The model is rational, based on
$\widehat{\su}(2)_1^{\oplus6}$ for both chiralities. Harvey and Moore interpreted its
supercurrents as six-qubit states and showed that the $N=1$ supercurrent is a stabilizer
state of the hexacode \cite{HM20}. Angius, Giaccari and Volpato wrote down the R-R charge
lattice of the model explicitly \cite{AGV}. A related structure appears in the chiral
setting where most vertex superalgebras of odd unimodular lattices of rank $24$ carry an $N=4$
structure \cite{HM18}.
The quotient of a K3 surface by a fixed-point-free holomorphic involution is an
Enriques surface \cite{FHSV,BEHV09}. The involution negates the holomorphic two-form and
preserves the K\"ahler form of an invariant metric.

Enriques sigma models are interesting for several reasons. An Enriques
surface is the simplest compact surface whose canonical bundle is
nontrivial but torsion; it has no holomorphic $2$-form, yet $2K_S = 0$,
so it carries a Ricci-flat metric inherited from its K3 cover. The
corresponding sigma model is therefore conformal with $N=(2,2)$
supersymmetry, but the spectral-flow operator, which on a Calabi-Yau
target is built from the holomorphic volume form, is not part of the
theory. Spectral flow now relates the theory to its $\mathbb{Z}_2$-twisted
sector, so the $N=2$ algebra does not extend to $N=4$, and the
$U(1)_R$ charges need not be integral throughout. Enriques models thus
sit just outside the Calabi-Yau class while staying close to K3, and
they offer a controlled setting to see which features of K3 models,
such as the charge lattice $\Gamma^{4,20}$, the four-plane description
of the moduli space~\cite{GHV, AM94} and their
symmetries, survive without spectral flow. They also matter for string
compactification: in the FHSV model~\cite{FHSV}, type II
strings on $(\mathrm{K3}\times T^2)/\mathbb{Z}_2$, with the Enriques
involution acting freely on K3 and combined with a reflection of $T^2$,
give a four-dimensional $N=2$ theory with a heterotic dual. Its
threshold corrections are governed by automorphic forms on the Enriques
moduli space~\cite{Harvey:1996ts}. Braun, Ebert, Hebecker and Valandro described the
action of an Enriques involution on the exceptional cycles of a Kummer degeneration
\cite{BEHV09}. Acharya gave an explicit Enriques limit of the form
$T^4/(\Z_2\times\Z_2)$ \cite[\S4.2]{Acharya20}, and Ishige constructed string orbifolds
using an Enriques involution of K3 \cite{Ishige26}. The Enriques elliptic genus is half the
K3 elliptic genus \cite{EguchiHikami13}. Here we determine the free involution arising from
an odd gluing code at the GTVW point and compute its action on the integral charge lattice.

Our earlier papers classify the even split-$\Z_4$ gluings of $A_3$ blocks at $d=2$ and
determine the low-order gaugings between the seven resulting bosonic theories
\cite{A3math,A3phys}. Here we study the odd self-dual gluings. Kawabata and Yahagi construct
the Ramond sector from the shadow \cite{KY23}, and Kawabata, Nishioka and Okuda describe
fermionization in terms of shifts of the momentum lattice \cite{KNO24}. For the split
pairing, each pair of even self-dual codes meeting in index two determines a unique odd
self-dual code containing their intersection. With the Ramond parity fixed by
\eqref{eq:ramond}, the nine orbits at $d=2$ give nine inequivalent spin theories. We
determine their spectra and identify the two supersymmetric members.

\begin{figure}[t]
\centering
\begin{tikzpicture}[font=\small, x=1.5cm, y=1.2cm,
  node/.style={circle, draw=#1!60!black, very thick, fill=#1!15, minimum size=10mm, inner sep=0pt},
  E/.style={line cap=round, draw=gray!65!black},
  free/.style={},
  nonfree/.style={dash pattern=on 5pt off 2.5pt},
  w1/.style={line width=1.3pt}, w4/.style={line width=1.8pt}, w8/.style={line width=3pt},
  halo/.style={line cap=round, draw=red!30, line width=10pt},
  badge/.style={circle, draw=gray!60!black, fill=white, inner sep=1.2pt, font=\scriptsize\bfseries, minimum size=4.6mm},
  sbadge/.style={badge, draw=red!70!black, text=red!70!black},
  prod/.style={font=\scriptsize, text=gray!45!black, fill=white, inner sep=1pt},
  call/.style={draw=red!70!black, fill=red!4, rounded corners=3pt, align=center, font=\scriptsize, inner sep=3pt}]
 \coordinate (F0) at (-2.8,0); \coordinate (M1) at (0,0); \coordinate (T) at (2.8,0);
 \coordinate (F2) at (0,1.8); \coordinate (M0) at (0,3.6);
 \coordinate (F1) at (0,-1.8); \coordinate (M2) at (2.8,-1.8);
 \draw[halo] (F1) -- (M1);
 \draw[halo] (M2) -- (T);
 \draw[E,free,w8] (F0) -- node[badge]{8} (M0);
 \node[prod] at (-2.05,2.15) {$\mathrm F\otimes\mathcal O$};
 \draw[E,free,w4] (F0) -- node[badge]{4} (M1);
 \draw[E,free,w8] (F2) -- node[badge]{8} (M0);
 \draw[E,free,w4] (F2) -- node[badge]{4} (M1);
 \node[prod] at (0.62,0.9) {$\mathcal O\otimes\mathcal O$};
 \draw[E,nonfree,w4] (M0) -- node[badge]{4} (T);
 \node[prod] at (2.0,2.2) {$\mathcal O\otimes\mathrm T$};
 \draw[E,nonfree,w4] (M1) -- node[badge]{4} (T);
 \draw[E,free,w8,draw=red!70!black] (F1) -- node[sbadge]{8} (M1);
 \draw[E,free,w4] (F1) -- node[badge]{4} (M2);
 \draw[E,nonfree,w1,draw=red!70!black] (M2) -- node[sbadge]{1} (T);
 \foreach \n/\l in {F0/{\mathrm F_0}, F1/{\mathrm F_1}, F2/{\mathrm F_2}}
   \node[node=blue] at (\n) {$\l$};
 \foreach \n/\l in {M0/{\mathrm M_0}, M1/{\mathrm M_1}, M2/{\mathrm M_2}}
   \node[node=orange] at (\n) {$\l$};
 \node[node=green] at (T) {$\mathrm T$};
 \node[call, anchor=east] (cF) at (-0.6,-0.95) {Enriques orbifold\\ $N=(2,2)$, $Z_{11}=12$};
 \draw[red!70!black, -{Stealth[length=4pt]}] (cF.east) to[bend left=15] (-0.1,-0.9);
 \node[call, anchor=west] (cK) at (3.35,-0.9) {GTVW K3\\ $N=(4,4)$, $Z_{11}=24$};
 \draw[red!70!black, -{Stealth[length=4pt]}] (cK.west) to[bend right=10] (2.9,-0.9);
 \begin{scope}[shift={(3.3,3.75)}, font=\scriptsize]
  \node[circle, draw=blue!60!black, very thick, fill=blue!15, minimum size=3mm, inner sep=0pt] at (0,0) {};
  \node[anchor=west] at (0.2,0) {free $\mathrm F_i$};
  \node[circle, draw=orange!60!black, very thick, fill=orange!15, minimum size=3mm, inner sep=0pt] at (0,-0.4) {};
  \node[anchor=west] at (0.2,-0.4) {mixed $\mathrm M_i$};
  \node[circle, draw=green!60!black, very thick, fill=green!15, minimum size=3mm, inner sep=0pt] at (0,-0.8) {};
  \node[anchor=west] at (0.2,-0.8) {torsion $\mathrm T$};
  \draw[E,line width=1.5pt] (-0.15,-1.25) -- (0.15,-1.25); \node[anchor=west] at (0.2,-1.25) {odd code $\Z_4^2$};
  \draw[E,nonfree,line width=1.5pt] (-0.15,-1.65) -- (0.15,-1.65); \node[anchor=west] at (0.2,-1.65) {odd code $\Z_4\oplus\Z_2^2$};
  \draw[halo, line width=6pt] (-0.15,-2.05) -- (0.15,-2.05); \node[anchor=west] at (0.2,-2.05) {supersymmetric};
 \end{scope}
\end{tikzpicture}
\caption{The $\Z_2$ web for two pairs. Nodes are the seven bosonic classes, coloured by
type; each edge carries exactly one $G_2$-orbit of odd codes (\cref{thm:d2}). The badge
and the line width give the orbit size, and dashed edges carry nonfree codes. The three
product theories are marked in grey. The two supersymmetric theories, the
Enriques orbifold model $\cl{\mathrm F_1}{\mathrm M_1}$ (\cref{sec:enriques}) and the GTVW K3 model $\cl{\mathrm M_2}{\mathrm T}$
(\cref{sec:gtvw}), are highlighted in red.}
\label{fig:web}
\end{figure}
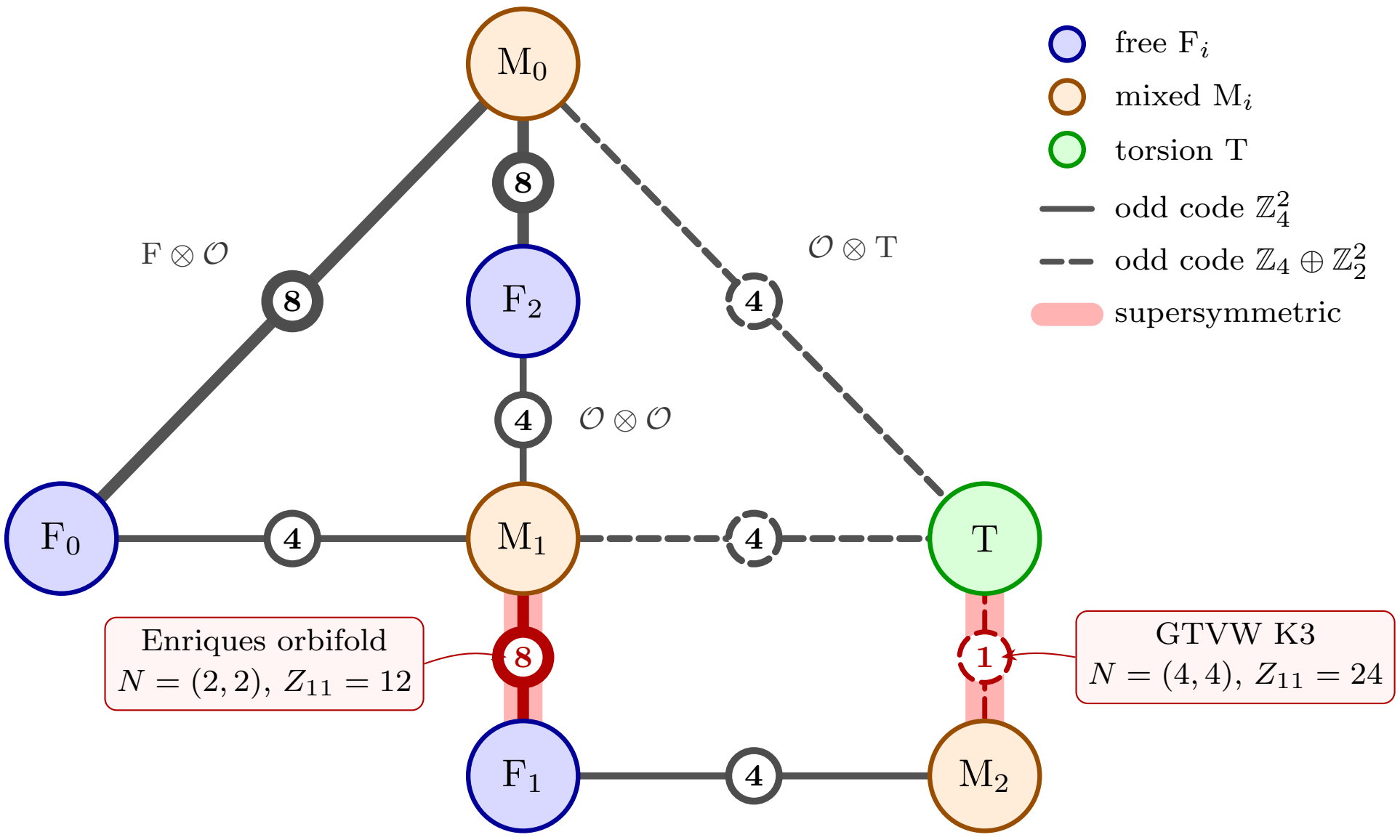

\Cref{fig:web} summarizes the outcome at $d=2$. Its nodes are the seven bosonic theories, and
each edge carries one odd code, hence one spin theory. Only two of the nine edges support
supersymmetry. The figure raises two questions that organize the first half of the paper: why
do precisely these two edges support supersymmetry, and how are the corresponding theories
related? We answer the first with a perfect-matching criterion for the chiral fields of weight
$3/2$ (\cref{thm:coverage}) and the second by showing that
$\cl{\mathrm F_1}{\mathrm M_1}$ is the orbifold of the GTVW K3 model
$\cl{\mathrm M_2}{\mathrm T}$ by the geometric lift of a free involution of Enriques type
(\cref{thm:enr-orbifold}).

In \Cref{sec:spin}, we show that the gluing code determines the full spin structure. A self-dual
code $\C$ gives an odd lattice exactly when the quadratic form $q$ does not vanish on $\C$.
Fermion parity is then $(-1)^f$ with $f=q/2$. We construct the
characteristic vector, and hence the Ramond shift, directly from $f$. The four partition functions $Z_{rs}$ become finite sums over
codewords, and we derive their modular transformations.

In \Cref{sec:fermionization}, we place these theories in the $\Z_2$ web where all bosonic and fermionic
theories of the family are topological boundary conditions of one abelian Chern-Simons
theory. Each odd code determines two even self-dual codes that meet in index two and
are related by gauging a non-anomalous $\Z_2$. Conversely, each such pair of even codes
determines a unique odd code. The bijection commutes with the block-monomial group $G_d$. For
$d=2$, the $45$ odd codes fall into nine $G_2$-orbits. They give nine
pairwise inequivalent spin theories at $c=6$, one on each edge of the web of
\cref{fig:web}; exactly three are tensor products of one-pair theories.

In \Cref{sec:susy}, we study the emerging supersymmetric models. Holomorphic NS fields of weight $3/2$ are momentum
ground states supported on exactly two blocks, and distinct supports are disjoint. For
each chirality separately, these pairs cover all $d$ blocks precisely when the full stress
tensor admits an $N=1$ supercurrent. Such a covering forces $d$ to be even. Summing the
six-boson generators over its pairs gives a chiral $N=2$ algebra at central charge $3d$ (\cref{thm:coverage}). At $d=2$, exactly two of the nine
theories are supersymmetric, $\cl{\mathrm M_2}{\mathrm T}$ and $\cl{\mathrm F_1}{\mathrm M_1}$.
Both have $N=(2,2)$ supersymmetry and their elliptic genera are $2\phi_{0,1}$ and $\phi_{0,1}$ with Witten indices $24$ and $12$ respectively.

Kawabata, Nishioka and Okuda obtained the GTVW model from each of two length-six
self-dual codes over $\F_5$ by the CSS construction \cite{KNO23}. \Cref{prop:gtvw} gives a
realization by a $G_2$-invariant odd code for the split pairing over $\Z_4$.
\Cref{thm:change} gives the local Clifford rotation relating the resulting supercurrent to
the hexacode state of Harvey and Moore \cite{HM20}. The second theory,
$\cl{\mathrm F_1}{\mathrm M_1}$, is the $\Z_2$ orbifold of the GTVW model by an involution $g$
that acts as a hexacode element in the Harvey-Moore coordinates (\cref{sec:enriques}, \cref{thm:enr-orbifold}). On
the charge lattice $\Gamma^{4,20}$, the invariant and anti-invariant lattices of $g$ are both
$\mathrm U\oplus\mathrm U(2)\oplus E_8(-2)$ (\cref{prop:enr-lattice}). The anti-invariant
algebraic lattice is then $D_{10}(-2)$, which has no roots, and the Enriques period theorem
therefore realizes $g$ as a free holomorphic involution $\iota$ of a K3 surface $X\simeq\Kum(\mathsf E_i\times\mathsf E_i)$ of Picard number $20$. At the rational point,
sixteen disjoint $(-2)$-curves of $X$ are collapsed with $B$-period $\tfrac12$. The
involution $\iota$ exchanges them in pairs, so eight such curves are collapsed on the
Enriques surface $S=X/\langle\iota\rangle$. Within the standard description of K3 sigma
models by four-planes in $\Gamma^{4,20}$ \cite{AM94,GHV}, $\cl{\mathrm F_1}{\mathrm M_1}$ is
therefore an orbifold point of the Enriques sigma model on $S$.

In \Cref{sec:higher}, we turn to gluings of more than two pairs, beginning with families
defined for every $d$. Graph codes $\C_B$ are odd exactly
when $B$ has a nonzero diagonal entry modulo four, and their characteristic vector is read
off from that diagonal. The coupled family $\C_d$ is indecomposable for $d\ge2$. Its lightest
odd NS states have weight $d/2+\tfrac38$, with multiplicity $8d\,6^d$, so for $d\ge2$ the theory
is not a product of one-pair theories with an odd factor. Binary symmetric graph codes have no holomorphic fields of weight
$3/2$ at all. A four-block graph code has $N=(2,2)$ supersymmetry with different left
and right matchings, which cannot happen for two blocks, and it is not a product of smaller
theories in the family.

The same section treats three pairs of blocks (\cref{sec:d3}). Under $G_3$, the $2345$ odd self-dual codes form
$74$ orbits: $41$ are free, $33$ are nonfree, and $46$ are indecomposable. By
\cref{thm:matching}, none of these theories is supersymmetric. Every code with chiral fields
of weight $3/2$ nevertheless contains an $N=2$ superconformal subalgebra with $c=6$ acting on
one pair of blocks. We illustrate this with a coupled free code and with a nonfree code
$\C_*$. Its chiral subspaces of weight $3/2$ have dimension $64$, twice the maximum for free
codes. Hence $\C_*$ is not equivalent to any free-code theory in the fixed three-block family.

\Cref{sec:disc} summarizes the main results and discusses open problems. \Cref{app:technical} contains the counting and
classification arguments, and \cref{app:enriques} the lattice computations for the Enriques realization.

\section{Spin CFTs from odd gluing codes}\label{sec:spin}
A two-dimensional spin CFT is specified by more data than a bosonic one. Its local
operators split into bosons and fermions under $(-1)^F$, its Hilbert space on the circle
has a Neveu-Schwarz and a Ramond sector, and on the torus it has four partition functions
$Z_{rs}$, one for each spin structure, which are permuted by $SL(2,\Z)$. For a Narain
theory with an odd momentum lattice, all of these data are determined by the lattice.

In this section we show that, for the $A_3$ gluing construction, each of them can be read off
from the gluing code. We first recall how a self-dual code $\C\subset M_d$ defines a
unimodular lattice with $c=\bar c=3d$, and show that the lattice is odd precisely when
the quadratic form $q$ does not vanish on $\C$; fermion parity is then the character
$(-1)^{f}$ with $f=q/2$. The Ramond sector is the shift of the lattice by half of a
characteristic vector, which we construct directly from $f$. This yields the four
partition functions as finite sums over codewords, together with their modular
transformations. The general count of odd self-dual codes is given in \cref{app:technical}.

\subsection{Odd lattices and fermion parity}\label{prop:odd}

Fix the Euclidean lattices
\[
 R=D_3=\{z\in\Z^3:\textstyle\sum_j z_j\equiv0\pmod2\},
 \qquad W=R^*=\Z^3\cup(\Z+\tfrac12)^3.
\]
For $g=(1,1,1)$ and $a\in\Z_4$, put $W_a=ag/2+R$. Then
$W/R\simeq\Z_4$ and
\begin{equation}\label{eq:disc}
 x\cdot y\equiv\frac{3ab}{4}\pmod\Z
 \qquad(x\in W_a,\ y\in W_b).
\end{equation}
On $M_d=\Z_4^d\oplus\Z_4^d$ define
\begin{equation}\label{eq:finite-forms}
 \beta((a,b),(a',b'))=a\cdot b'+b\cdot a',
 \qquad q(a,b)=a\cdot b\pmod4.
\end{equation}
Write $\pi:W^d\oplus W^d\to M_d$ for reduction modulo $R^d\oplus R^d$.
For a subgroup $\C\subset M_d$, set
\[
 \Lam(\C)=\pi^{-1}(\C).
\]
The fixed real bilinear and positive forms are
\begin{equation}\label{eq:forms}
 \eta((x,y),(x',y'))=x\cdot y'+y\cdot x',\qquad
 \HH((x,y),(x',y'))=x\cdot x'+y\cdot y'.
\end{equation}
The left and right momenta are
\[
 p_L=\frac{x+y}{\sqrt2},\qquad p_R=\frac{x-y}{\sqrt2},
 \qquad (h,\bar h)=\left(\frac{|p_L|^2}{2},\frac{|p_R|^2}{2}\right)
\]
for momentum ground states. Thus $h-\bar h=\eta(z,z)/2$ and $h+\bar h=\HH(z,z)/2$. For an
integer triple $n$ with $n/2\in W$, the label of $n/2$ is $a\equiv3(n_1+n_2+n_3)\pmod4$
\cite[Sec.~2]{A3math}.

If $\C=\C^\perp$ with respect to $\beta$, then $\Lam(\C)$ is
integral and unimodular for $\eta$. It is odd if and only if
$q|_\C\ne0$. In the odd case,
\begin{equation}\label{eq:f}
 f:\C\longrightarrow\F_2,\qquad f(c)=q(c)/2\pmod2
\end{equation}
is a nonzero homomorphism, and a state of label $c$ has parity
$(-1)^{f(c)}$ and spin
\[
 h-\bar h\equiv\frac{f(c)}2\pmod\Z.
\]
To see this, let $c\in\C$. Self-orthogonality gives
$2q(c)=\beta(c,c)=0\pmod4$. Thus $q(c)\in\{0,2\}$.
If $z,z'$ lift $c,c'$, respectively, then
\begin{equation}\label{eq:congr}
 \eta(z,z')\equiv\tfrac34\beta(c,c')\pmod\Z,\qquad
 \tfrac12\eta(z,z)\equiv\tfrac34 q(c)\pmod\Z.
\end{equation}
The first congruence gives integrality. The lattice dual is contained
in $W^d\oplus W^d$, and its label subgroup is $\C^\perp=\C$;
hence $\Lam(\C)$ is unimodular. The second congruence gives
$\eta(z,z)\equiv f(c)\pmod2$. On $\C$ the polarization identity
reduces to $q(c+c')=q(c)+q(c')\pmod4$, proving additivity.
Oscillator excitations change the spin by an integer.

The lattice $\Lam(\C)$ has signature $(3d,3d)$. At the fixed
positive form $\HH$, the associated spin lattice theory has
$c_L=c_R=3d$. Its NS sector is $\Lam(\C)$, graded by $(-1)^f$. We write
$\C_0=\ker f$ and $\C_1=\C\setminus\C_0$.

\subsection{Characteristic shifts and spin sectors}\label{prop:characteristic}
Let $\C=\C^\perp$ be odd and $L=\Lam(\C)$. Put
$U=\C\bmod2\subset\F_2^{2d}$, with induced split pairing
$\bar\beta$. Since $q(2v)=0\pmod4$, the homomorphism $f$ factors
through a nonzero linear form $\bar f:U\to\F_2$. Choose
$w=(\alpha,\gamma)\in\F_2^d\oplus\F_2^d$ such that
\begin{equation}\label{eq:character}
 \bar f(u)=\bar\beta(w,u),\qquad
 f(a,b)=\alpha\cdot b+\gamma\cdot a\pmod2.
\end{equation}
The entries of binary vectors are taken in $\{0,1\}$.

Define
\[
 \kappa=(2\alpha_1g,\ldots,2\alpha_dg;
          2\gamma_1g,\ldots,2\gamma_dg),\qquad
 \delta=\frac\kappa2,\qquad \nu=(2\alpha,2\gamma).
\]
Then $\kappa\in R^d\oplus R^d\subset L$ is characteristic and
\begin{equation}\label{eq:characteristic-norms}
 \eta(\kappa,\kappa)=24\alpha\cdot\gamma,\qquad
 \eta(\delta,\delta)=6\alpha\cdot\gamma\in2\Z.
\end{equation}
The Ramond momentum set and its parity are
\begin{equation}\label{eq:ramond}
 L_{\mathrm R}=L+\delta=\pi^{-1}(\C+\nu),\qquad
 P(l+\delta)=(-1)^{f(\pi(l))}\quad(l\in L).
\end{equation}
The Ramond coset and parity do not depend on $w$.

To verify this, note that since $2g\in R$, one has $\kappa\in L$. If $x\in W_a$,
then $2x\bmod4$ is obtained from $ag$ by adding one of
$000,220,202,022$. Consequently
$2g\cdot x\equiv a\pmod2$. For $l=(x,y)$ with label $(a,b)$,
\[
 \eta(\kappa,l)\equiv\alpha\cdot b+\gamma\cdot a
 =f(a,b)\equiv\eta(l,l)\pmod2.
\]
This is the characteristic condition. The norm identities follow
from $g\cdot g=3$. Translation by $\delta$ adds $\nu$ to the labels.
Moreover,
\[
 e^{2\pi i\eta(\delta,l)}=(-1)^{f(\pi(l))},\qquad
 \eta(\kappa,\delta)=12\alpha\cdot\gamma\in2\Z.
\]
Thus $e^{\pi i\eta(\kappa,l+\delta)}=(-1)^{f(\pi(l))}$.

Suppose $w'$ is another choice and put $h=w'-w\pmod2$.
Then $h\in U^\perp$, so $2h\in\C^\perp=\C$. Since $q(2h)=0$,
we have $2h\in\C_0:=\ker f$. Thus $\nu'-\nu\in\C_0$,
and the change of $w$ amounts to reindexing the coset
$\C+\nu$ by an element of $\C_0$.

\subsection{Theta functions and modular transformations}\label{prop:modular}
Put $q_\tau=e^{2\pi i\tau}$ and
$\bar q_\tau=e^{-2\pi i\bar\tau}$, and denote the Dedekind
eta function by $\eta_D$. Define, for $r,s\in\F_2$,
\begin{equation}\label{eq:Zrs}
 Z_{rs}(\tau,\bar\tau)
 =\frac{1}{|\eta_D(\tau)|^{6d}}
 \sum_{p\in L+r\delta}e^{\pi i s\eta(\kappa,p)}
 q_\tau^{|p_L|^2/2}\bar q_\tau^{|p_R|^2/2}.
\end{equation}
The indices $r$ and $s$ specify the momentum shift and parity
insertion, respectively. Thus $r=0$ is the NS sector, $r=1$ the R sector, and $s=1$
inserts $(-1)^F$. For $a,b\in\Z_4$, put
\[
 \Theta_{ab}=\sum_{x\in W_a,\ y\in W_b}
 q_\tau^{|x+y|^2/4}\bar q_\tau^{|x-y|^2/4}.
\]
We get:
\begin{equation}\label{eq:Zrs-code}
 Z_{rs}=\frac{1}{|\eta_D|^{6d}}
 \sum_{(a,b)\in\C}(-1)^{s f(a,b)}
 \prod_{i=1}^d\Theta_{a_i+2r\alpha_i,\,b_i+2r\gamma_i}.
\end{equation}

The four functions in \eqref{eq:Zrs} satisfy
\begin{equation}\label{eq:modular}
 Z_{rs}(\tau+1)=Z_{r,s+r+1}(\tau),\qquad
 Z_{rs}(-1/\tau)=Z_{s,r}(\tau),
\end{equation}
with indices modulo two and the corresponding transformation
of $\bar\tau$. They are independent of the representative $w$.

For $p=l+r\delta$ with $l\in L$, the characteristic condition and
\eqref{eq:characteristic-norms} give $\eta(p,p)\equiv(r+1)\eta(\kappa,l)$ and
$\eta(\kappa,p)\equiv\eta(\kappa,l)\pmod2$, which gives the $T$-transformation. Since
$L=L^*$, Poisson summation exchanges the shift $r\delta$ and the insertion $s\delta$. The
possible phase $e^{2\pi irs\eta(\delta,\delta)}$ is trivial, and the sign of the shift is
immaterial because $2\delta=\kappa\in L$ and $\eta(\kappa,\delta)\in2\Z$. Independence of $w$
follows from Section~\ref{prop:characteristic}.

The lattice cocycle may be chosen with commutator
\begin{equation}\label{eq:cocycle}
 \frac{\epsilon(l,m)}{\epsilon(m,l)}
 =(-1)^{\eta(l,m)+f(\pi(l))f(\pi(m))}.
\end{equation}
The exponent is an alternating bilinear form modulo two,
since $\eta(l,l)\equiv f(\pi(l))$. Prescribing cocycle values
on ordered pairs of basis vectors of $L$ gives a
bimultiplicative choice satisfying \eqref{eq:cocycle}.

\section{\texorpdfstring{The nine spin theories at $c=6$}{The nine spin theories at c=6}}\label{sec:fermionization}

All theories of \cref{sec:spin}, bosonic and fermionic, are topological boundary conditions of
one abelian Chern-Simons theory $\mathcal Z_d$. \Cref{sec:bulk} reviews this standard
symmetry-TFT picture \cite{KS11,GK16,GK21,KOZ22,FMT22}, specialized to our discriminant form, and interprets the Ramond label $\nu$ in the bulk. In \Cref{sec:neighbours}, we
state the resulting correspondence between odd codes and $\Z_2$ gaugings of even codes, and in
\cref{sec:d2} we construct the case of two pairs. Its nine spin theories are the edges of the web in
\cref{fig:web}, and \cref{thm:d2} shows that these edges exhaust the possibilities.

\subsection{A toric code}\label{sec:bulk}

The lattice $R^d\oplus R^d$ is even with discriminant group $M_d$ and discriminant form
$\tfrac34q\bmod1$, by \eqref{eq:congr}. Its momentum sums
\begin{equation}\label{eq:Psi}
 \Psi_c=\frac1{|\eta_D|^{6d}}\sum_{z\in\pi^{-1}(c)}q_\tau^{|p_L|^2/2}\bar q_\tau^{|p_R|^2/2}
 =\frac1{|\eta_D|^{6d}}\prod_{i=1}^d\Theta_{a_ib_i},\qquad c=(a,b)\in M_d,
\end{equation}
transform in the Weil representation of $(M_d,\tfrac34q)$,
\begin{equation}\label{eq:weil}
 \Psi_c(\tau+1)=e^{2\pi i\cdot\frac34q(c)}\,\Psi_c(\tau),\qquad
 \Psi_c(-1/\tau)=\frac1{4^d}\sum_{c'\in M_d}e^{-2\pi i\cdot\frac34\beta(c,c')}\,\Psi_{c'}(\tau),
\end{equation}
by the spin formula $h-\bar h\equiv\tfrac34q(c)$ and Poisson summation. These are the modular
data of the abelian Chern-Simons theory $\mathcal Z_d$ with anyons $c\in M_d$, spins
$\theta_c=e^{2\pi i\cdot\frac34q(c)}$ and braiding $B(c,c')=e^{2\pi i\cdot\frac34\beta(c,c')}$.
A topological boundary condition is a maximal set of mutually transparent lines that can end
on the boundary; shrinking the slab gives a two-dimensional theory with a contribution
$\Psi_c$ from each such line. Bosonic boundaries are Lagrangian subgroups \cite{KS11}, that
is, the even self-dual codes $L$, with $Z_L=\sum_{c\in L}\Psi_c$. In an odd self-dual code the
lines of $\C_1$ are fermions, $\theta_c=-1$, and the boundary requires a spin structure
\cite{GK16}. The slab then gives
\begin{equation}\label{eq:Zferm-slab}
 Z_{rs}=\sum_{c\in\C}(-1)^{s f(c)}\,\Psi_{c+r\nu},
\end{equation}
which is \eqref{eq:Zrs-code}. Since $\beta(\nu,c)=2f(c)$ for $c\in\C$,
\begin{equation}\label{eq:ramond-line}
 B(\nu,c)=(-1)^{f(c)}\qquad(c\in\C),
\end{equation}
and by $\C^\perp=\C$ the lines with this property form exactly the coset $\nu+\C$. The
Ramond line $\nu$ is thus the bulk counterpart of the spin structure: wrapped along time it
inserts $(-1)^F$, and wrapped along space it shifts the endpoints to the Ramond coset.

An odd code can be condensed in two steps. Its even part $\C_0=\ker f$ is even and
isotropic; condensing it leaves
\begin{equation}\label{eq:A-group}
 \mathcal A_\C=\C_0^\perp/\C_0,\qquad |\mathcal A_\C|=\frac{16^d}{(4^d/2)^2}=4 .
\end{equation}
For any $c_1\in\C_1$ one has $q(\nu)=0$, $q(c_1)=2$, $q(\nu+c_1)=0$, $2\nu=0$, $2c_1\in\C_0$
and $\beta(\nu,\nu+c_1)=2$. Hence $\mathcal A_\C\simeq\Z_2^2$ contains two bosons
$e=[\nu]$, $m=[\nu+c_1]$ with mutual braiding $-1$ and their fusion $\psi=[c_1]$, a fermion:
$\mathcal A_\C$ is the toric code (\cref{tab:TC}), for every odd code and every $d$.

\begin{table}[H]
\centering
\renewcommand{\arraystretch}{1.15}
\begin{tabular}{c c c c c l}
\toprule
anyon & representative & lines of $\mathcal Z_d$ & $q$ & $\theta$ & sector of the spin theory\\
\midrule
$1$ & $0$ & $\C_0$ & $0$ & $1$ & NS, $(-1)^F=+1$\\
$\psi$ & $c_1$ & $\C_1$ & $2$ & $-1$ & NS, $(-1)^F=-1$\\
$e$ & $\nu$ & $\nu+\C_0$ & $0$ & $1$ & R, $(-1)^F=+1$\\
$m$ & $\nu+c_1$ & $\nu+\C_1$ & $0$ & $1$ & R, $(-1)^F=-1$\\
\bottomrule
\end{tabular}
\caption{The toric code $\mathcal A_\C=\C_0^\perp/\C_0$ attached to an odd code $\C$.}
\label{tab:TC}
\end{table}

\begin{figure}[H]
\centering
\begin{tikzpicture}[>=Stealth, font=\small,
  box/.style={draw, rounded corners=3pt, align=center, inner sep=5pt, fill=gray!6, minimum width=4.2cm}]
 \node[box] (B0) at (0,2.6) {$\mathcal B_0=\C_0\cup(\nu+\C_0)$\\[2pt] condense $\langle e\rangle$};
 \node[box] (B1) at (7.4,2.6) {$\mathcal B_1=\C_0\cup(\nu+\C_1)$\\[2pt] condense $\langle m\rangle$};
 \node[box] (F)  at (0,0) {$\C=\C_0\cup\C_1$\\[2pt] condense $\langle\psi\rangle$};
 \node[box] (FA) at (7.4,0) {$\C\otimes\mathrm{Arf}$\\[2pt] same lattice, $Z_{11}\mapsto-Z_{11}$};
 \draw[<->, thick] (B0) -- node[above]{gauge $\Z_2$} node[below]{$e\leftrightarrow m$} (B1);
 \draw[<->, thick] (F) -- node[above]{stack $\mathrm{Arf}$} (FA);
 \draw[<->, thick] (B0) -- node[left]{fermionize} (F);
 \draw[<->, thick] (B1) -- node[right, align=left]{fermionize} (FA);
\end{tikzpicture}
\caption{The bosonization square of an odd code $\C$. All four theories share the even part
$\C_0$ and are boundaries of the toric code $\C_0^\perp/\C_0$.}
\label{fig:square}
\end{figure}
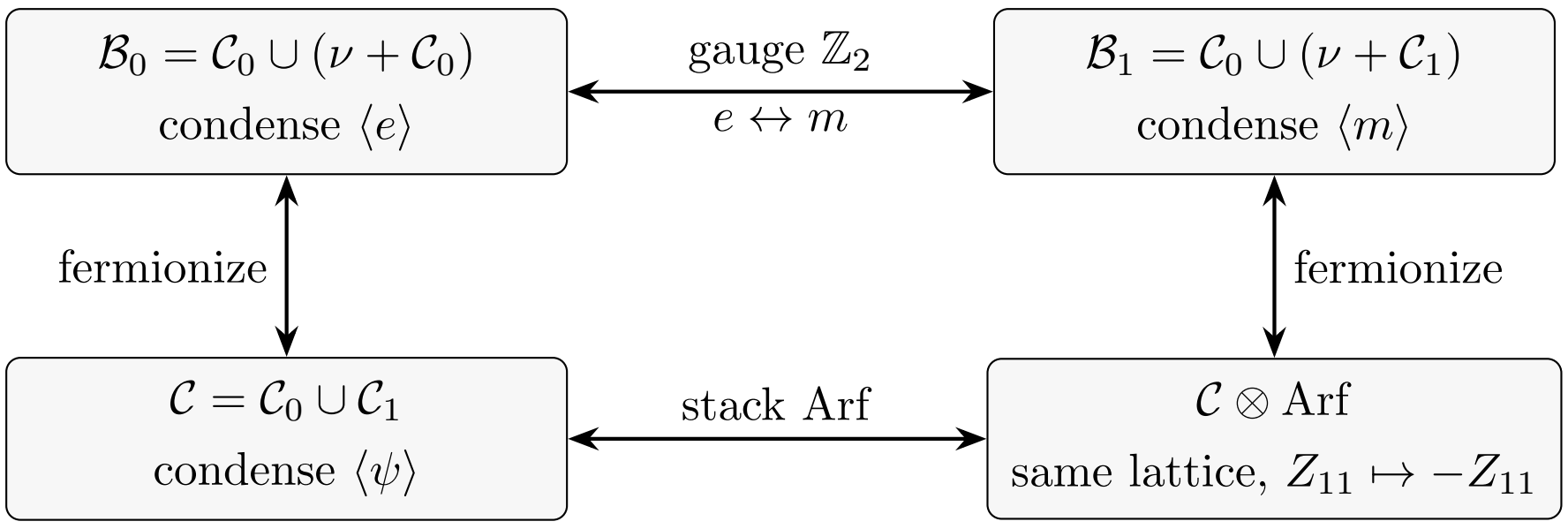

The toric code has three boundaries, condensing $\langle e\rangle$, $\langle m\rangle$ or
$\langle\psi\rangle$. Lifted to $M_d$ they are the three self-dual codes containing $\C_0$:
the even codes $\B_0=\C_0\cup(\nu+\C_0)$ and $\B_1=\C_0\cup(\nu+\C_1)$, and $\C$ itself. The
slab gives
\begin{equation}\label{eq:dictionary}
\begin{aligned}
 Z_{\mathcal B_0}&=Z_1+Z_e, &\qquad Z_{00}&=Z_1+Z_\psi, &\qquad Z_{10}&=Z_e+Z_m,\\
 Z_{\mathcal B_1}&=Z_1+Z_m, & Z_{01}&=Z_1-Z_\psi, & Z_{11}&=Z_e-Z_m.
\end{aligned}
\end{equation}
In particular, the Witten index $Z_{11}=Z_e-Z_m$ is the difference of the two Ramond anyon
characters. These relations are the standard fermionization and orbifold formulas
\cite{GK16,KTT19}. Reversing the Ramond parity exchanges $\B_0$ and $\B_1$ and replaces
$Z_{11}$ by $-Z_{11}$, which gives the theory $\C\otimes\mathrm{Arf}$ (\cref{fig:square}).

\subsection{Even unimodular neighbours}\label{sec:neighbours}

At the lattice level this is the classical neighbour construction: an odd unimodular lattice
$L$ of signature divisible by eight has even sublattice $L_0$ with $L_0^*/L_0\simeq\Z_2^2$,
and the two cosets other than $L_0$ and $L\setminus L_0$ complete $L_0$ to the two even
neighbours of $L$; their union is the shadow \cite{Kneser},
\cite[Chs.~16--17]{CS99}. For Narain code CFTs the corresponding statement is
\cite[Thm.~2.1]{KNO24}; see also \cite{KY23,KNO23}. The following proposition is its
code-theoretic form for the split $\Z_4$ pairing. We include the short proof because the
bijection and its $G_d$-equivariance are used in \cref{sec:d2}.

\begin{proposition}\label{prop:edges}
Let $d\ge1$.
\begin{enumerate}[label=\textup{(\alph*)}]
\item \textbf{From a spin theory to two bosonic theories.} For every odd self-dual code
$\C\subset M_d$, with $\C_0=\ker f$, $\C_1=\C\setminus\C_0$ and $\nu$ as in
\cref{prop:characteristic},
\begin{equation}\label{eq:neighbours}
 \B_0=\C_0\cup(\nu+\C_0),\qquad \B_1=\C_0\cup(\nu+\C_1)
\end{equation}
are distinct even self-dual codes, independent of $w$, with
$\B_0\cap\B_1=\C_0$ and $|\C_0|=\tfrac12\,4^d$. They are related by gauging a non-anomalous
$\Z_2$, and
\begin{equation}\label{eq:neighbourZ}
 Z_{\mathcal B_0}=\tfrac12(Z_{00}+Z_{01}+Z_{10}+Z_{11}),\qquad
 Z_{\mathcal B_1}=\tfrac12(Z_{00}+Z_{01}+Z_{10}-Z_{11}).
\end{equation}
\item \textbf{From a $\Z_2$ edge to a unique odd code.} If $\B\neq\B'$ are even self-dual
codes with $I=\B\cap\B'$ and $|I|=\tfrac12\,4^d$, then there is a unique odd self-dual code
$\C$ with $\{\B_0,\B_1\}=\{\B,\B'\}$, namely
\[
 \C=I\cup(b+b'+I)\qquad\text{for any } b\in\B\setminus I,\ b'\in\B'\setminus I,
 \qquad\text{with } \C_0=I .
\]
In the language of \cref{sec:bulk}, $I^\perp/I$ is a toric code whose three boundaries are
$\B$, $\B'$ and $\C$.
\item \textbf{T-duality.} The maps $\C\mapsto\{\B_0,\B_1\}$ and $\{\B,\B'\}\mapsto\C$ are
mutually inverse and commute with the block-monomial group $G_d$. Hence
\[
 \#\bigl\{\{\B,\B'\}:\ \B\ne\B'\ \text{even self-dual},\ |\B\cap\B'|=\tfrac12\,4^d\bigr\}
 =N_{\rm odd}(d),
\]
and the bijection descends to $G_d$-orbits.
\end{enumerate}
\end{proposition}

\begin{proof}
(a) Recall that
\[
 2\nu=0,\qquad q(\nu)=0,\qquad \beta(\nu,c)=2f(c)\quad(c\in\C).
\]
Since $f\ne0$, $\nu\notin\C$. Fix $c_1\in\C_1$. The sets
$\B_0=\C_0\cup(\nu+\C_0)$ and $\B_1=\C_0\cup(\nu+c_1+\C_0)$
are subgroups of order $4^d$, because $2c_1\in\C_0$. They are even, since
\[
 q(\nu+c)=q(c)+\beta(\nu,c)=2f(c)+2f(c)=0\pmod4.
\]
Polarization and their orders give self-duality. Their nontrivial cosets modulo $\C_0$ are
distinct, so
\[
 \B_0\cap\B_1=\C_0,\qquad |\C_0|=4^d/2.
\]
For $v\in\B_1\setminus\C_0$, the character
\[
 \chi_v(c)=\exp\!\left(2\pi i\,\frac34\beta(v,c)\right),\qquad c\in\B_0,
\]
is $+1$ on $\C_0$ and $-1$ on $\nu+\C_0$. Its invariant sector is $\C_0$, and the even
extension $\B_1$ supplies the twisted-sector projection. This is the non-anomalous $\Z_2$
gauging between the two neighbours.

(b) Choose $b\in\B\setminus I$ and $b'\in\B'\setminus I$. Since $\B/I$ and $\B'/I$ have
order two, $2b,2b'\in I$, so $2\beta(b,b')=\beta(2b,b')=0$. If $\beta(b,b')=0$, then $b$ is
orthogonal to all of $\B'=I\cup(b'+I)$, hence belongs to $(\B')^\perp=\B'$, a
contradiction. Consequently
\[
 \beta(b,b')=2,\qquad q(b+b')=2.
\]
Thus
\[
 \C=I\cup(b+b'+I)
\]
is an odd isotropic subgroup of order $4^d$, hence is self-dual, with $\C_0=I$.

The quotient $I^\perp/I$ has order $|M_d|/|I|^2=4$. Its distinct nonzero classes $b+I$
and $b'+I$ have order two, so it is $\Z_2^2$. Since $I$ is even and isotropic, $q$ descends
to $I^\perp/I$, and the three nonzero classes have $q$-values $0,0,2$. Every self-dual code
containing $I$ lies in $I^\perp$ and is the inverse image of an order-two subgroup of
$I^\perp/I$. These inverse images are exactly the two even extensions $\B,\B'$ and the
unique odd extension $\C$. Applied to $I=\C_0$ for the code $\C$ of part (a), the same
argument shows that the even extensions of $\C_0$ are exactly $\B_0,\B_1$.

(c) The constructions in (a) and (b) are inverse to each other, and they commute with every automorphism preserving $q$, in particular with $G_d$.
Hence the number of labelled unordered $\Z_2$ edges equals $N_{\rm odd}(d)$, and the
correspondence descends to simultaneous $G_d$-orbits. At the lattice level, an isometry
preserving $\eta$ and $\HH$ carries the even sublattice and its two even neighbours to the
corresponding objects. This gives the asserted compatibility with T-duality.
Finally, \eqref{eq:neighbourZ} follows by separating $\C_0$ and $\C_1$ in the four spin sums,
and the replacement of $w$ by $w'$ changes $\nu$ by an element of $\C_0$, which leaves the
unions \eqref{eq:neighbours} unchanged.
\end{proof}

Note that edge equivalence requires a simultaneous isometry of the embedded pair $\{\B,\B'\}$, not
merely separate equivalence of its endpoints. The uniqueness in (b) concerns the odd code.
For spin theories we fix the Ramond-parity convention of \cref{prop:characteristic};
reversing it gives the Arf partner $\C\otimes\mathrm{Arf}$, which sits on the same edge with
$\B_0$ and $\B_1$ exchanged. Each edge thus carries one odd code, and one spin theory up to
stacking with $\mathrm{Arf}$.

\subsection{\texorpdfstring{Classification for two pairs}{Classification for two pairs}}\label{sec:d2}

We now specialize to two hyperbolic pairs. Of the $67$ self-dual codes in $M_2$, $22$ are even and $45$ are odd
(\cref{tab:counts}). Under $G_2$ the even codes fall into the seven classes of \cref{tab:d2-even}:
three free classes $\mathrm F_0,\mathrm F_1,\mathrm F_2$ of type $\Z_4^2$, three mixed classes
$\mathrm M_0,\mathrm M_1,\mathrm M_2$ of type $\Z_4\oplus\Z_2^2$, and the torsion code
$\mathrm T=2M_2$. These are the bosonic classes of \cite{A3math}. By \cref{prop:edges}, the
$\Z_2$ gaugings between these theories are the pairs of even codes meeting in index two, and
these pairs are in bijection with the $45$ odd codes, $9$ of type $\Z_4\oplus\Z_2^2$ and
$36$ of type $\Z_4^2$. Each odd code sits on the edge joining the classes of its neighbours
$\B_0,\B_1$, and we denote the spin theory on the edge $XY$ by $\cl XY$. \Cref{thm:d2}
shows that exactly nine class pairs occur,
\[
 \mathrm F_0\mathrm M_0,\ \mathrm F_0\mathrm M_1,\ \mathrm F_1\mathrm M_1,\
 \mathrm F_1\mathrm M_2,\ \mathrm F_2\mathrm M_0,\ \mathrm F_2\mathrm M_1,\
 \mathrm M_0\mathrm T,\ \mathrm M_1\mathrm T,\ \mathrm M_2\mathrm T ,
\]
which form the $\Z_2$ web of \cref{fig:web}.

\begin{table}[H]
\centering
\setlength{\tabcolsep}{6pt}
\begin{tabular}{c l c c}
\toprule
Class & Generators & Size & Type\\
\midrule
$\mathrm F_0$ & $\w{0001},\w{0010}$ & 4 & $\Z_4^2$\\
$\mathrm F_1$ & $\w{0011},\w{1300}$ & 4 & $\Z_4^2$\\
$\mathrm F_2$ & $\w{0210},\w{2001}$ & 4 & $\Z_4^2$\\
$\mathrm M_0$ & $\w{0001},\w{0020},\w{2000}$ & 4 & $\Z_4\oplus\Z_2^2$\\
$\mathrm M_1$ & $\w{0011},\w{0002},\w{2200}$ & 4 & $\Z_4\oplus\Z_2^2$\\
$\mathrm M_2$ & $\w{1113},\w{1131},\w{1311}$ & 1 & $\Z_4\oplus\Z_2^2$\\
$\mathrm T$ & $\w{2000},\w{0200},\w{0020},\w{0002}$ & 1 & $\Z_2^4$\\
\bottomrule
\end{tabular}
\caption{The seven $G_2$-classes of even self-dual codes in $M_2$, with coordinates
$(a_1,a_2,b_1,b_2)$. The sizes sum to $22$.}
\label{tab:d2-even}
\end{table}

\begin{theorem}\label{thm:d2}
The $45$ odd self-dual codes in $M_2$ form exactly nine orbits under the block-monomial
group $G_2$ (of order $32$), one on each of the nine edges above. Representatives, orbit
sizes and group types are listed in \cref{tab:d2-orbits}. The nine spin theories are
pairwise inequivalent, and exactly three of them are tensor products of one-pair theories.
\end{theorem}

\begin{table}[H]
\centering
\setlength{\tabcolsep}{6pt}
\begin{tabular}{c l c c}
\toprule
Spin theory & Generators & Orbit size & Type\\
\midrule
$\cl{\mathrm F_0}{\mathrm M_0}$ & $\w{0001},\w{2010}$ &8&$\Z_4^2$\\
$\cl{\mathrm F_0}{\mathrm M_1}$ & $\w{0011},\w{2201}$ &4&$\Z_4^2$\\
$\cl{\mathrm F_1}{\mathrm M_1}$ & $\w{0011},\w{1302}$ &8&$\Z_4^2$\\
$\cl{\mathrm F_1}{\mathrm M_2}$ & $\w{0211},\w{1302}$ &4&$\Z_4^2$\\
$\cl{\mathrm F_2}{\mathrm M_0}$ & $\w{0210},\w{2011}$ &8&$\Z_4^2$\\
$\cl{\mathrm F_2}{\mathrm M_1}$ & $\w{0201},\w{2010}$ &4&$\Z_4^2$\\
$\cl{\mathrm M_0}{\mathrm T}$ & $\w{2010},\w{0002},\w{0200}$ &4&$\Z_4\oplus\Z_2^2$\\
$\cl{\mathrm M_1}{\mathrm T}$ & $\w{0211},\w{0002},\w{2200}$ &4&$\Z_4\oplus\Z_2^2$\\
$\cl{\mathrm M_2}{\mathrm T}$ & $\w{1111},\w{0022},\w{0202}$ &1&$\Z_4\oplus\Z_2^2$\\
\bottomrule
\end{tabular}
\caption{The nine $G_2$-orbits of odd self-dual codes in $M_2$. Coordinates are
$(a_1,a_2,b_1,b_2)$, and the listed words generate the codes over $\Z_4$. The sizes sum to
$45$. In the first six rows, $\B_0$ is the mixed neighbour and $\B_1$ the free neighbour;
in the last three, $\B_0=\mathrm T$.}
\label{tab:d2-orbits}
\end{table}

\begin{proof}
By \cref{tab:counts}, there are $n_1(2)=9$ singular residue lines and
$n_2(2)=6$ singular residue planes. The nine singular residue lines have three
$G_2$-orbits, of sizes $4,4,1$. Each line has a unique odd lift, by \eqref{eq:Nodd} with
$r=1$, giving the last three rows.

The six singular residue planes split into four coordinate planes and two noncoordinate
planes. Over a coordinate plane, the lifts are graphs with
\[
 B=\begin{pmatrix}2t_1&b\\-b&2t_2\end{pmatrix},
 \qquad b\in\{0,2\},\quad (t_1,t_2)\ne(0,0).
\]
For each $b$, diagonal weight one gives an orbit of size eight, and diagonal weight two
gives one of size four. These are the rows $\cl{\mathrm F_0}{\mathrm M_0}$,
$\cl{\mathrm F_2}{\mathrm M_1}$, $\cl{\mathrm F_2}{\mathrm M_0}$, $\cl{\mathrm F_0}{\mathrm M_1}$,
respectively for $(t_1,t_2;b)=(1,0;0),(1,1;0),(1,0;2),(1,1;2)$.

For a noncoordinate plane use the same matrix with $b$ odd. Pair signs interchange
$b=1,3$, pair permutations interchange $t_1,t_2$, and a pair exchange interchanges the two
residue planes. Diagonal weights one and two give orbits of sizes eight and four, with
neighbours $\mathrm F_1,\mathrm M_1$ and $\mathrm F_1,\mathrm M_2$. The former has chiral
weight-$3/2$ states and the latter has none, so these orbits are distinct.

As for the inequivalence, let $(\Delta_{\rm e},N_{\rm e})$ be the weight and multiplicity of the
first nonvacuum even NS momentum shell, and $(\Delta_{\rm o},N_{\rm o})$ those of the first
odd shell. With $t$ recording $\Delta=h+\bar h$, they follow from
\[
 \Theta_{\NS,\varepsilon}(t)
 =\sum_{c\in \C_\varepsilon}\prod_{j=1}^4\theta_{c_j}(t),\qquad
 \theta_a(t)=\sum_{x\in W_a}t^{|x|^2/2}.
\]
The results are in \cref{tab:d2-spectra}. All rows differ. Restoring the common oscillator
factor preserves these distinctions, so the full parity-resolved NS spectra are different.
The count of nine uses the fixed Ramond parity.

Now, for the products, let $\mathrm F=\langle\w{10}\rangle$ and $\mathrm T=2\Z_4^2$ be the two
even one-pair classes, and let $\cO=\langle\w{12}\rangle\sim\langle\w{21}\rangle$ be the odd
class. The product theories are exactly
\[
 \cl{\mathrm F_0}{\mathrm M_0}=\mathrm F\otimes\cO,\qquad
 \cl{\mathrm F_2}{\mathrm M_1}=\cO\otimes\cO,\qquad
 \cl{\mathrm M_0}{\mathrm T}=\cO\otimes \mathrm T.
\]
Their generators in \cref{tab:d2-orbits} exhibit the decompositions. These exhaust odd
products of one-pair theories in this family, and the spectral table excludes equivalence
of any remaining row to such a product. The neighbour classes in \cref{tab:d2-orbits} are
obtained by computing $\B_0,\B_1$ for each representative and locating them in
\cref{tab:d2-even}.
\end{proof}

\begin{table}[ht]
\centering
\setlength{\tabcolsep}{5pt}
\begin{tabular}{c cc cc ccc c c}
\toprule
& \multicolumn{2}{c}{NS even} & \multicolumn{2}{c}{NS odd} & \multicolumn{3}{c}{R ground} & & \\
\cmidrule(lr){2-3}\cmidrule(lr){4-5}\cmidrule(lr){6-8}
Spin theory & $\Delta_{\rm e}$ & $N_{\rm e}$ & $\Delta_{\rm o}$ & $N_{\rm o}$ &
$\Delta_{\Ra}$ & $N_{\Ra}^+$ & $N_{\Ra}^-$ & $N_{3/2}$ & $Z_{11}$\\
\midrule
$\cl{\mathrm F_0}{\mathrm M_0}$&$3/8$&8&$7/8$&48&$3/8$&0&8&0&--\\
$\cl{\mathrm F_0}{\mathrm M_1}$&$1/2$&12&$11/8$&576&$3/8$&0&16&0&--\\
$\cl{\mathrm F_1}{\mathrm M_1}$&$3/4$&32&$5/4$&384&$1/2$&12&0&32&$12$\\
$\cl{\mathrm F_1}{\mathrm M_2}$&$1$&120&$5/4$&768&$3/4$&0&64&0&--\\
$\cl{\mathrm F_2}{\mathrm M_0}$&$1/2$&12&$5/4$&384&$3/8$&8&0&0&--\\
$\cl{\mathrm F_2}{\mathrm M_1}$&$1/2$&12&$7/8$&96&$3/4$&64&0&0&--\\
$\cl{\mathrm M_0}{\mathrm T}$&$1/2$&18&$7/8$&48&$3/8$&0&8&0&--\\
$\cl{\mathrm M_1}{\mathrm T}$&$1/2$&12&$5/4$&768&$1/2$&12&0&0&--\\
$\cl{\mathrm M_2}{\mathrm T}$&$1$&264&$3/2$&2048&$1/2$&24&0&64&$24$\\
\bottomrule
\end{tabular}
\caption{Low-lying spectra of the nine spin theories at $c=6$. $\Delta=h+\bar h$ refers to
momentum ground states. The Ramond columns give the lightest Ramond momenta and their
multiplicities with parity $(-1)^F=\pm1$ in the convention \eqref{eq:ramond}; reversing
the Ramond parity exchanges $N_\Ra^+$ and $N_\Ra^-$. $N_{3/2}$ is the number of NS states of
weight $(3/2,0)$, equal to the number of weight $(0,3/2)$. The Witten index $Z_{11}$ is
listed when it is constant; for the other theories it depends on $\tau$.}
\label{tab:d2-spectra}
\end{table}

Only $\cl{\mathrm F_1}{\mathrm M_1}$ and $\cl{\mathrm M_2}{\mathrm T}$ have holomorphic
fields of weight $3/2$, so only these two can be supersymmetric. Their Ramond ground states
sit at $h=\bar h=c/24=1/4$, all with the same parity, and their Witten indices are constant.
These are signatures of supersymmetry, but Ramond data alone do not detect it (see below). In \cref{sec:susy} we show that both theories have
$N=(2,2)$ supersymmetry, identify $\cl{\mathrm M_2}{\mathrm T}$ with a K3 sigma model, and
we show in \cref{sec:enriques} that $\cl{\mathrm F_1}{\mathrm M_1}$ is an orbifold point of an Enriques sigma model.

Indeed, the theories $\cl{\mathrm F_1}{\mathrm M_1}$
and $\cl{\mathrm M_1}{\mathrm T}$ both have twelve lowest Ramond momentum states of positive
parity, at $\Delta_\Ra=1/2$, but only $\cl{\mathrm F_1}{\mathrm M_1}$ has chiral fields of
weight $3/2$. The criterion of \cref{sec:susy} is therefore formulated in terms of these
fields.

\section{\texorpdfstring{Supersymmetry and the GTVW K3 model}{Supersymmetry and the GTVW K3 model}}\label{sec:susy}

An $N=1$ superconformal structure with stress tensor $T$ requires a holomorphic primary $G$
of weight $3/2$ in the NS sector with
\[
 G(z)G(w)\sim\frac{2c/3}{(z-w)^3}+\frac{2T(w)}{z-w} .
\]
In a lattice theory, holomorphic fields of weight $3/2$ are rare. We first show that they
have a rigid structure, which rules out supersymmetry when $d$ is odd. We then construct
the supercurrent explicitly for the two candidate theories at $d=2$, $\cl{\mathrm F_1}{\mathrm M_1}$
and $\cl{\mathrm M_2}{\mathrm T}$ (\cref{tab:d2-spectra}), and prove that for even $d$,
coverage of all blocks is also sufficient. We identify the second with a K3
sigma model and treat the first in \cref{sec:enriques}.


\subsection{Chiral support and the \texorpdfstring{$N=1$}{N=1} obstruction}

\begin{theorem}\label{thm:matching}
Let $\C=\C^\perp\subset M_d$ be odd. Every NS state
of weight $(3/2,0)$ or $(0,3/2)$ is a momentum ground state
supported on exactly two $A_3$ blocks. For either chirality,
the distinct two-block supports are pairwise disjoint.
A supercurrent for the full stress tensor requires these
supports to cover all $d$ blocks.
For odd $d$, neither chirality admits an $N=1$
supercurrent for the full stress tensor.
\end{theorem}

\begin{proof}[Proof]
For a left-chiral NS state, $y=x$, and
\[
 h=|x|^2+N,\qquad N\in\Z_{\ge0}.
\]
The smallest nonzero squared norm in $W$ is $3/4$.
There is no left-chiral momentum of weight $1/2$.
Therefore a state of weight $3/2$ has $N=0$ and
$|x|^2=3/2$.

Put $n=2x\in\Z^{3d}$. In each block, the three components
of $n$ have the same parity. A nonzero even triple has
squared norm at least four. An odd triple has squared norm
at least three, with next possible value eleven. Since
$|n|^2=6$, exactly two blocks contain odd triples,
each of the form $(\pm1,\pm1,\pm1)$; all remaining
blocks vanish. In terms of labels, $\C$ therefore contains
$(a,a)$, where $a$ is odd at exactly two positions and zero
elsewhere.

If $(a,a)$ and $(b,b)$ have two-block supports meeting in
one block, then $a\cdot b$ is odd and
\[
 \beta((a,a),(b,b))=2a\cdot b=2\pmod4,
\]
contradicting self-orthogonality. Hence the set of supports
is a matching. Let $V\subset\R^{3d}$ be the sum of the
coordinate spaces associated with the covered blocks. Then
\begin{equation}\label{eq:support-bound}
 \dim V\le6\left\lfloor\frac d2\right\rfloor.
\end{equation}

A left-chiral NS field of weight $3/2$ has the form
$G=\sum_p c_pV_p$, where $V_p$ denotes a momentum vertex
operator with $p$ supported in $V$.
The neutral quadratic terms in the product $G(z)G(w)$
come from pairs $p,-p$ and have coefficient matrices
in the span of $pp^T$. In particular, these matrices
vanish on $V^\perp$.

The $N=1$ operator product requires
\[
 G(z)G(w)\sim\frac{2(3d)/3}{(z-w)^3}
               +\frac{2T(w)}{z-w},\qquad
 T=-\frac12\sum_{j=1}^{3d}{:}(\partial\phi_j)^2{:}.
\]
The quadratic coefficient matrix of $T$ has rank $3d$.
Thus $V=\R^{3d}$ is necessary. If $d$ is odd,
\eqref{eq:support-bound} rules this out.
The right-chiral case has $y=-x$, labels $(a,-a)$,
and pairing $-2a\cdot b$; the proof is identical.
\end{proof}

When $d$ is even, coverage of all blocks is necessary. For $d=2$ it is also sufficient.
A covering label $(a,a)$ has $a$ odd in both positions, and $-a$ is also a label, so the
chiral weight-$3/2$ momenta contain $P_-$ or $P_+$ in the notation of
\cref{sec:susy-d2}. A sign change on one pair maps $P_+$ to $P_-$, and the supercurrent \eqref{eq:G}
then applies. In \cref{thm:coverage} we show
that coverage is sufficient for every even $d$. The statement concerns the full stress
tensor; it does not exclude superconformal subalgebras
on a proper union of paired blocks.

\subsection{Conditions on a supercurrent}

By \cref{thm:matching}, a holomorphic field of weight $3/2$ in these theories contains no
oscillators: it is a sum of pure vertex operators $V_p={:}e^{ip\cdot\phi}{:}$ with $p_R=0$.
Since such an operator has weight $h=\tfrac12|p|^2$, the momenta that can appear are those
with $|p|^2=3$. We therefore make the ansatz
\begin{equation}\label{eq:G-ansatz}
 G(z)=\sum_{p\in P}c_p\,V_p(z),\qquad |p|^2=3,
\end{equation}
where $P$ is a set of such chiral momenta, closed under $p\mapsto-p$, and ask when $G$ is
an $N=1$ supercurrent for the stress tensor $T=-\tfrac12\sum_j{:}(\partial\phi_j)^2{:}$ of
the bosons spanned by $P$, whose number we denote by $c$. The vertex operators carry
cocycle factors $\epsilon(p,q)$ that make the fermionic operators anticommute,
$\epsilon(p,q)\,\epsilon(q,p)^{-1}=(-1)^{p\cdot q+1}$ for $p,q\in P$, so that
\[
 V_p(z)\,V_q(w)=\epsilon(p,q)\,(z-w)^{p\cdot q}\,{:}e^{ip\cdot\phi(z)}e^{iq\cdot\phi(w)}{:}.
\]
The $N=1$ algebra requires that the product of $G$ with itself produce only the identity
and the stress tensor,
\[
 G(z)G(w)\sim\frac{2c/3}{(z-w)^3}+\frac{2T(w)}{z-w}.
\]
A pair of terms $V_pV_q$ is singular only when $p\cdot q<0$. Since $|p|^2=|q|^2=3$, there
are three cases, and each gives one condition on the coefficients \cite{HM18}. With
$a_p=c_pc_{-p}\,\epsilon(p,-p)$:\label{lem:conditions}
\begin{enumerate}[label=\textup{(\alph*)}]
\item $q=-p$. These pairs give the identity and quadratic terms in $\partial\phi$, which
must reproduce the central term and the full stress tensor, every boson weighted equally:
\[
 \sum_p a_p\,pp^T=2\,I .
\]
\item $p\cdot q=-1$, so $r=p+q$ has $|r|^2=4$. These pairs give weight-two vertex operators
$V_r$, which must cancel:
\[
 \sum_{p+q=r}c_pc_q\,\epsilon(p,q)=0\qquad\text{for every } r \text{ with } |r|^2=4 .
\]
\item $p\cdot q=-2$, so $r=p+q$ has $|r|^2=2$. These pairs give weight-one currents
$V_r$ and $\partial\phi\,V_r$, which must cancel:
\[
 \sum_{p+q=r}c_pc_q\,\epsilon(p,q)\,(p-q)=0\qquad\text{for every } r \text{ with } |r|^2=2 .
\]
\end{enumerate}
The sums in (b) and (c) run over ordered pairs in $P\times P$, and the trace of (a) gives
$3\sum_pa_p=2c$, which is the central term.

For the ansatz \eqref{eq:G-ansatz}, conditions (a), (b) and (c) are also sufficient: if
they hold, $G$ is an $N=1$ supercurrent for $T$ with central charge $c$.

Each $V_p$ with $|p|^2=3$ is a primary of weight $3/2$, so
\[
 T(z)G(w)\sim\frac{3G(w)}{2(z-w)^2}+\frac{\partial G(w)}{z-w}.
\]
It remains to check $GG$. Integrality and Cauchy--Schwarz restrict singular pairings to
$p\cdot q=-3,-2,-1$.

For $p\cdot q=-3$, one has $q=-p$. The cocycle commutator gives
$\epsilon(p,-p)/\epsilon(-p,p)=(-1)^{-3+1}=1$, so $a_{-p}=a_p$, and the terms odd in $p$
cancel. Condition (a) gives the simple pole $2T/(z-w)$; taking the trace gives the central
term $\sum_pa_p=2c/3$.

For $p\cdot q=-1$, the coefficient of $V_{p+q}/(z-w)$ vanishes by (b). For $p\cdot q=-2$,
the double pole cancels because $\epsilon(q,p)=-\epsilon(p,q)$. The remaining simple-pole
coefficient at momentum $r$ is proportional to
\[
 \frac12\sum_{p+q=r}c_pc_q\epsilon(p,q)(p-q),
\]
which vanishes by (c). The factor $1/2$ accounts for ordered pairs and does not affect the
zero condition. These exhaust the singular terms. Together with the $TG$ and $TT$ OPEs,
they give the $N=1$ algebra.

\subsection{The supercurrents for two pairs}\label{sec:susy-d2}

We now look for a supercurrent that verifies the previous conditions. For $d=2$ there are six
left-moving bosons, $x=(x_1,\ldots,x_6)$, with $x_1,x_2,x_3$ in the first $A_3$ block and
$x_4,x_5,x_6$ in the second. By \cref{thm:matching}, the only holomorphic fields of
weight $3/2$ are vertex operators $V_{p_s}$ with
\[
 p_s=\frac{s}{\sqrt2},\qquad s\in\{\pm1\}^6,\qquad |p_s|^2=3 ,
\]
that is, momenta with one odd triple $(\pm\tfrac12,\pm\tfrac12,\pm\tfrac12)$ of $x$ in each
block. These $64$ momenta split into two halves of $32$ according to the overall sign
$s_1s_2\cdots s_6$, and we write
\[
 P_\pm=\{p_s:\ s_1s_2\cdots s_6=\pm1\}.
\]
In code language, a block has label $1$ when it contains an even number of minus signs and
$3$ otherwise, so $P_-$ consists of the momenta with labels $(\w{13};\w{13})$ and
$(\w{31};\w{31})$. \label{lem:P}
For example, in
$\cl{\mathrm F_1}{\mathrm M_1}$, with code $\langle\w{0011},\w{1302}\rangle$ whose words are
$(u,3u,t,t+2u)$, the only words of the form $(a,a)$ are $\w{1313}$ and $\w{3131}$, so its
holomorphic weight-$3/2$ momenta are exactly $P_-$. In $\cl{\mathrm M_2}{\mathrm T}$, all
four labels $\w{11},\w{13},\w{31},\w{33}$ occur, and its holomorphic weight-$3/2$ momenta are
all of $P_+\cup P_-$ (\cref{tab:d2-spectra}).

The vertex operators need cocycle signs, which make the fermionic operators anticommute.
Writing $n=\sqrt2\,p$, so that the momenta of interest are integer vectors $n=s$ with
$\tfrac12 n\cdot m=p\cdot q$, we use
\begin{equation}\label{eq:eps}
 \epsilon(n,m)=(-1)^{\,m_6\sum_{k=1}^{5}(n_k-n_6)/2}.
\end{equation}
This choice is bimultiplicative and satisfies
$\epsilon(n,m)\,\epsilon(m,n)=(-1)^{p\cdot q+|p|^2|q|^2}$, which is the commutator
\eqref{eq:cocycle} for holomorphic momenta. Any other choice with the same commutator only
changes the sign of individual $V_p$, which can be absorbed into the coefficients.

For $s\in\{\pm1\}^6$, let $x_i=(1-s_i)/2\in\F_2$ record the minus signs of $s$, and let
\[
 Q(x)=x_1x_2+x_2x_4+x_4x_3+x_3x_5+x_5x_1
\]
be the quadratic form of the pentagon $1\!-\!2\!-\!4\!-\!3\!-\!5\!-\!1$. Then
\begin{equation}\label{eq:G}
 G(z)=\frac1{2\sqrt2}\sum_{p_s\in P_-}(-1)^{Q(x)}\,V_{p_s}(z)
\end{equation}
is an $N=1$ supercurrent for the full stress tensor of the six bosons,
\[
 G(z)G(w)\sim\frac{4}{(z-w)^3}+\frac{2T(w)}{z-w},\qquad c=6 .
\]
It applies to every theory whose holomorphic weight-$3/2$ momenta contain $P_-$; at $d=2$
these are $\cl{\mathrm F_1}{\mathrm M_1}$ and $\cl{\mathrm M_2}{\mathrm T}$. The same
construction with $s\mapsto-s$ on the right-movers gives $\bar G$, so both theories have
$N=(1,1)$ supersymmetry. Both are in fact $N=(2,2)$.

To show that $G$ works, we check the three conditions of \cref{lem:conditions}. First, no extra currents (c). These would come from two momenta in $P_-$ adding up to a
vector of norm two. That happens only if the two sign vectors are opposite in all but one
entry, and then their overall signs $s_1\cdots s_6$ differ, so they cannot both lie in
$P_-$. Condition (c) is therefore automatic.

Second, the stress tensor (a). This condition involves only the pairs $(p,-p)$. The
pentagon signs satisfy $c_{-p}=-c_p$, and the cocycle gives $\epsilon(p,-p)=-1$, so every
pair contributes the same weight, $a_p=\tfrac18$. Summing over the $32$ momenta,
\[
 \sum_{p\in P_-}a_p\,pp^T=\frac1{16}\sum_{s_1\cdots s_6=-1}ss^T=2\,I ,
\]
since the off-diagonal products $s_is_j$ cancel. All six bosons are treated equally, and
$G\,G$ reproduces the full stress tensor.

Third, no weight-two operators (b). These would come from pairs adding up to one of the
sixty vectors of norm four. For $p_s,p_t\in P_-$, the cocycle \eqref{eq:eps} is
\[
 \epsilon(s,t)=(-1)^{t_6\sum_{k=1}^5(s_k-s_6)/2}=-1,
\]
because its exponent modulo two is $\sum_i x_i=1$. Fix $r=p_s+p_t$ with $|r|^2=4$. The
equality $p_s\cdot p_t=-1$ means that $s,t$ differ at four coordinates, a set $D$, and
agree at the other two, a set $K$. The vector $r$ fixes the signs on $K$. If
$d=\mathbf1_D$, the bit vector of $t$ is $x+d$. Thus the coefficient in condition (b) is
\[
 -\frac18\sum_{x\in A_r}(-1)^{Q(x)+Q(x+d)},\qquad
 A_r=\{x:x|_K\text{ fixed},\ \textstyle\sum_i x_i=1\}.
\]
Let $A$ be the binary adjacency matrix of the cycle $1,2,4,3,5$, with vertex $6$ isolated.
Then
\[
 Q(x)+Q(x+d)=Q(d)+(Ad)\cdot x.
\]
For $i\in D$, $(Ad)_i$ is the parity of its degree in the induced graph on $D$. These
parities are not all equal. If $6\notin D$, this graph is a four-vertex path, with degree
parities $1,0,0,1$. If $6\in D$, the other three vertices form a path or an edge with an
isolated vertex; there are two odd-degree vertices and at least one even-degree vertex.

Choose $i,j\in D$ with $(Ad)_i\ne(Ad)_j$. The involution
\[
 x\longmapsto x+e_i+e_j
\]
preserves $A_r$ and changes the exponent by one. It pairs every summand with its negative.
Therefore the coefficient vanishes for every $r$, proving (b). This is cancellation in the
OPE, not absence of weight-two fields from the theory.

All three conditions hold, so $G$ is a supercurrent.

\subsection{\texorpdfstring{The perfect-matching criterion}{The perfect-matching criterion}}\label{sec:criterion}
The six-boson construction extends to any number of blocks
and turns the necessary condition of \cref{thm:matching} into a criterion.

\begin{theorem}[Perfect-matching criterion]\label{thm:coverage}
Let $\C=\C^\perp\subset M_d$ be an odd code, and equip the associated theory with the standard
positive form. Fix one chirality. An $N=1$ supercurrent for the full stress tensor of that
chirality exists if and only if the distinct two-block supports of its chiral Neveu-Schwarz
momentum fields of weight $3/2$ form a perfect matching of the $d$ blocks. Whenever this
condition holds, the theory admits a chiral $N=2$ superconformal structure of central charge
$3d$. If the condition holds in both chiralities, the theory admits $N=(2,2)$ supersymmetry.
The two matchings may differ.
\end{theorem}

\Cref{thm:matching} supplies necessity: the distinct supports are disjoint pairs, and an
uncovered block prevents a supercurrent from generating the full stress tensor. The proof
below supplies the converse. For a perfect matching, the supercurrents on distinct pairs have
regular mixed operator products, so their sum generates the full stress tensor. The pairwise
$N=2$ generators likewise combine to give the stated chiral algebra.

\begin{proof}
Necessity is \cref{thm:matching}. Suppose the supports cover all blocks. By
\cref{thm:matching} they are pairwise disjoint, so they form a perfect matching
$S_1,\ldots,S_m$ with $m=d/2$. A covering label on $S_j$ and its negative supply all momenta
in one of the sets $P_\pm$ on the six coordinates of that pair. Reflecting one coordinate
interchanges $P_+$ and $P_-$ and preserves all inner products, so the construction of
\eqref{eq:G} applies to either. In the $P_-$ coordinates of $S_j$ put
\[
 G_j(z)=\frac1{2\sqrt2}\sum_{p_s\in P_-}(-1)^{Q(x)}\,V^{(j)}_{p_s}(z),\qquad x=(1-s)/2 ,
\]
with cocycle rephasings absorbed into the coefficients. As shown above,
\[
 G_j(z)G_j(w)\sim\frac4{(z-w)^3}+\frac{2T_j(w)}{z-w},
\]
where $T_j$ is the stress tensor of the six bosons on $S_j$. For $i\neq j$ the momenta in
$G_i$ and $G_j$ are orthogonal, so the factor $(z-w)^{p\cdot q}$ in their vertex-operator
product has exponent zero and the mixed OPE is regular. Hence $G=\sum_jG_j$ and
$T=\sum_jT_j$ satisfy
\[
 G(z)G(w)\sim\frac{4m}{(z-w)^3}+\frac{2T(w)}{z-w}
 =\frac{2(3d)/3}{(z-w)^3}+\frac{2T(w)}{z-w},
\]
and $T$ is the full stress tensor because the pairs cover all blocks. On each pair, let
$G_j^\pm$ be the terms with $s_1=\pm1$ and $J_j=i\sqrt2\,\partial\phi_{j,1}$; by
\cref{sec:k3}, $(T_j,J_j,G_j^+,G_j^-)$ generate $N=2$ at $c=6$. All mixed OPEs between
different pairs, including those of the Heisenberg currents $J_j$, are regular, so summing
each generator over $j$ gives $N=2$ at $c=6m=3d$. The right-movers are treated in the same
way with labels $(a,-a)$.
\end{proof}

The remaining gluing data can still couple different pairs: the construction produces a
superconformal algebra for the full stress tensor without requiring the lattice theory to
factor across the matching.

\paragraph{The nine theories at $d=2$.} For two blocks the only perfect matching is
$\{1,2\}$. By \cref{thm:matching}, every chiral NS field of weight $3/2$ is supported on both
blocks, so the matching is attained in a given chirality exactly when that chirality has such
fields. By \cref{tab:d2-spectra}, $N_{3/2}$ is nonzero only for $\cl{\mathrm F_1}{\mathrm M_1}$
and $\cl{\mathrm M_2}{\mathrm T}$, and it is the same in both chiralities. \Cref{thm:coverage}
therefore gives $N=(2,2)$ supersymmetry for these two theories, and it excludes an $N=1$
supercurrent for the full stress tensor, in either chirality, for the other seven.

\subsection{Two superconformal models}\label{sec:k3}
Fix $k\in\{1,\ldots,6\}$ and put $J=i\sqrt2\,\partial\phi_k$. Split the supercurrent
\eqref{eq:G} as $G=G^++G^-$, where $G^\pm$ is the sum over the $p_s\in P_-$ with $s_k=\pm1$.
Then $G^\pm$, $J$ and $T$ generate the $N=2$ superconformal algebra at $c=6$,
\[
 G^+(z)G^-(w)\sim\frac{c/3}{(z-w)^3}+\frac{J(w)}{(z-w)^2}+\frac{T(w)+\tfrac12\partial J(w)}{z-w},
 \qquad G^\pm(z)G^\pm(w)\sim0 .
\]
The same holds for the right-movers. Hence $\cl{\mathrm F_1}{\mathrm M_1}$ and
$\cl{\mathrm M_2}{\mathrm T}$ have $N=(2,2)$ supersymmetry.

To see this, consider $J(z)J(w)\sim2/(z-w)^2=(c/3)/(z-w)^2$ and $J(z)V_{p_s}(w)\sim s_kV_{p_s}(w)/(z-w)$,
so $G^\pm$ has charge $\pm1$. A pair of terms of $G^\pm G^\pm$ with $p\cdot q=-1$ contributes
only to momenta $r$ with $\sqrt2\,r_k=\pm2$. All pairs adding up to such an $r$ have the same
sign of $s_k$, so these sums vanish by condition (b). There are no pairs with $p\cdot q\le-2$
inside $G^\pm$, so $G^\pm G^\pm$ is regular. In $G^+G^-$, the terms with $p\cdot q=-1$
vanish for the same reason, since $\epsilon(p,q)=\epsilon(q,p)$ when $p\cdot q=-1$. The pairs
$(p,-p)$ with $s_k=+1$ give
\[
 \sum_{s_k=+1}a_p=2=\frac c3,\qquad
 \sum_{s_k=+1}a_p\,p=\sqrt2\,e_k,\qquad
 \sum_{s_k=+1}a_p\,pp^T=I ,
\]
because $a_p=1/8$ and the signs $s_j$, $j\ne k$, are balanced over the $16$ momenta. These
produce the identity, $J$, and $T+\tfrac12\partial J$ in the triple, double and simple poles.

Every $k$ gives an $N=2$ structure. For
$\cl{\mathrm M_2}{\mathrm T}$, $J/2$ is the Cartan current of the $k$-th
$\widehat{\su}(2)_1$. The conformal field theoretic elliptic genus
\[
 \mathcal E(\tau,z)=\mathrm{Tr}_{\Ra}\,(-1)^F\,y^{J_0}\,q_\tau^{L_0-1/4}\,
 \bar q_\tau^{\bar L_0-1/4},\qquad y=e^{2\pi iz},
\]
can be evaluated from \eqref{eq:Zrs-code} with $y^{J_0}$ inserted in the $k$-th coordinate.
It is independent of $\bar\tau$; elliptic genera of code CFTs were studied systematically
in \cite{KY24}. We find
\begin{equation}\label{eq:EG}
 \mathcal E_{\cl{\mathrm M_2}{\mathrm T}}=2\,\phi_{0,1},\qquad
 \mathcal E_{\cl{\mathrm F_1}{\mathrm M_1}}=\phi_{0,1},\qquad
 \phi_{0,1}(\tau,z)=4\sum_{i=2}^4\frac{\theta_i(\tau,z)^2}{\theta_i(\tau,0)^2},
\end{equation}
for every $k$. The first is the elliptic genus of K3 \cite{EOTY89}. The second is half of it.

\subsection{The GTVW K3 model}\label{sec:gtvw}
Unitary $N=(4,4)$ theories at $c=6$ with spectral flow are expected to be sigma models on
$T^4$ or on K3, with Witten index $0$ and $24$, respectively. \Cref{tab:d2-spectra} gives
$Z_{11}=24$ for $\cl{\mathrm M_2}{\mathrm T}$. It is the K3 model of Gaberdiel, Taormina, Volpato and Wendland (GTVW) \cite{GTVW14}, the
$\Z_2$-orbifold of the $D_4$-torus model, whose $N=(4,4)$ preserving symmetry group is
$\Z_2^8:\mathbb M_{20}$. GTVW showed that this model is a rational theory based on
$\widehat{\su}(2)_1^{\oplus6}$ for both chiralities; we use the form of its state space
given in \cite[Sec.~3.1]{HM20}.

\begin{proposition}\label{prop:gtvw}
The spin theory $\cl{\mathrm M_2}{\mathrm T}$, with code
$\C_{\rm K3}=\langle\w{1111},\w{0022},\w{0202}\rangle$ and the Ramond parity of
\eqref{eq:ramond}, is the GTVW K3 model. Its NS and Ramond state spaces are
\begin{equation}\label{eq:gtvw}
 \HH_{\NS}=\bigoplus_{\substack{s\in\F_2^6\\ |s|\ \mathrm{even}}}\ \bigoplus_{x\in\F_2}
 \mathcal V_s\otimes\bar{\mathcal V}_{s+x\mathbf1},\qquad
 \HH_{\Ra}=\bigoplus_{\substack{s\in\F_2^6\\ |s|\ \mathrm{odd}}}\ \bigoplus_{x\in\F_2}
 \mathcal V_s\otimes\bar{\mathcal V}_{s+x\mathbf1},
\end{equation}
with $(-1)^F=(-1)^x$, where $\mathcal V_s=\bigotimes_{\alpha=1}^6\mathcal V_{s_\alpha}$ and
$\mathcal V_0,\mathcal V_1$ are the two irreducible $\widehat{\su}(2)_1$ modules.
\end{proposition}

\begin{proof}
\emph{Currents.} The code contains $2\cdot\w{1111}+\w{0202}=\w{2020}$ and $\w{0202}$, that
is, $(2e_j;2e_j)$ for $j=1,2$. The label $2$ in a block contains the six vectors $\pm e_k$.
Hence $L=\Lam(\C_{\rm K3})$ contains $(x,y)=(\pm e_k,\pm e_k)$ and $(\pm e_k,\mp e_k)$ for
all six coordinates $k$, which are chiral momenta with $p_L=\pm\sqrt2e_k$, $p_R=0$ and
$p_L=0$, $p_R=\pm\sqrt2e_k$. These are the roots of $A_1^6\oplus A_1^6$, so $L$ contains
$\Lambda_0=\sqrt2\Z^6\oplus\sqrt2\Z^6$ and the theory contains
$\widehat{\su}(2)_1^{\oplus6}$ in each chirality.

\emph{Gluing.} Every word $(a,b)$ of $\C_{\rm K3}$ has $a_i+b_i$ even, so $x+y$ and $x-y$
are integral, and $L\subset\Lambda_0^*$. A class of $L/\Lambda_0$ is recorded by
$(s,\tilde s)=(x+y,\,x-y)\bmod2\in\F_2^6\oplus\F_2^6$, and the $\widehat{\su}(2)_1^6$
module it carries is $\mathcal V_s\otimes\bar{\mathcal V}_{\tilde s}$. In each block,
$s+\tilde s\equiv2x\equiv a\,g\pmod2$, so $s+\tilde s=x\mathbf1$ with $x\equiv a_1\equiv
a_2\pmod2$, which holds for all three generators. Moreover $f=q/2$ equals $a_1\bmod2$ on
the generators, so $(-1)^f=(-1)^x$. The weight of $s$ in a block with label $(a,b)$ is
$\equiv(a+b)/2\pmod2$, which is even on the three generators, so $|s|$ is even on the NS
sector. Since $|L/\Lambda_0|=|\det\Lambda_0|^{1/2}=64$, the NS classes are all the $64$
pairs $(s,s+x\mathbf1)$ with $|s|$ even. The Ramond shift $\nu=(\w{0002})$ changes the
weight of $s$ by one in the second block, so the Ramond classes are the pairs with $|s|$
odd, with the same parity rule. This is \eqref{eq:gtvw}.

\emph{Identification.} By \cite[Sec.~3.1]{HM20}, the GTVW model is
$\bigoplus_{(s,\tilde s)\in\mathcal S}\mathcal V_s\otimes\bar{\mathcal V}_{\tilde s}$ with
$\mathcal S=\{(s,s+x\mathbf1)\}$, where $e^{i\pi x}=(-1)^{F_L+F_R}$ and $\sum_\alpha
s_\alpha\bmod2$ separates the NS-NS sector from the R-R sector. This is \eqref{eq:gtvw},
with the same fermion parity. Both theories are lattice theories of the same extension of
$A_1^6\oplus A_1^6$, by Frenkel-Kac, and hence are equivalent.
\end{proof}

The two length-six $\F_5$ codes of \cite{KNO23} each give the GTVW model. In the
present family it is the unique $G_2$-invariant odd code $\C_{\rm K3}$. We now identify its
supercurrent in the six-qubit basis of \cite{HM20}.

\paragraph{The supercurrent as the hexacode state.}
Harvey and Moore showed that the GTVW supercurrents are six-qubit states: the $64$
holomorphic fields of weight $3/2$ span the module $(\mathbf2,\ldots,\mathbf2)$ of
$\su(2)^6$, identified with $(\mathbb C^2)^{\otimes6}$, and the $N=1$ supercurrent is the hexacode
stabilizer state $\Psi_{\rm HM}$ \cite[eqs.~(3.9), (3.22) and Sec.~3.4]{HM20}. 

The zero modes of $\widehat{\su}(2)_1^{\oplus6}$ act on the $64$ momenta $p_s$ by flipping
one sign $s_k$. In the units $n=\sqrt2\,p$ of \eqref{eq:eps} the roots are $n=\pm2e_k$, and
$\epsilon(2e_k,s)=-1$ for all $s$, so the basis of $(\mathbb C^2)^{\otimes6}$ generated from the highest weight state by the
lowering operators is $|s\rangle=(-1)^{\#\{k:s_k=+1\}}V_{p_s}$ (up to normalization). On
$P_-$ this sign is constant. Since $(\mathbf2,\ldots,\mathbf2)$ is irreducible, this
identification agrees with that of \cite{HM20} up to a scalar. Writing $x_k=1$ for spin down,
the supercurrent \eqref{eq:G} is the state
\begin{equation}\label{eq:G-state}
 |G\rangle=\frac1{4\sqrt2}\sum_{x\in\F_2^6,\ |x|\ \mathrm{odd}}(-1)^{Q(x)}\,|x\rangle .
\end{equation}
The two states are related by an explicit local Clifford rotation. In the same spin basis,
the Harvey-Moore state \cite[eq.~(3.9)]{HM20} can be written as
\begin{equation}\label{eq:HMparam}
 \Psi=\sum_{a,b,c,t\in\F_2}
 i^{a+b+c}(-1)^{ab+ac+bc+t(a+b+c)}\,
 |a,a+t,b,b+t,c+t,c\rangle,
\end{equation}
with addition inside the ket modulo two; the sixteen kets are the sixteen spin-down subsets
listed in \cite[eq.~(3.9)]{HM20}. Thus $\langle G|G\rangle=1$, $\langle\Psi|\Psi\rangle=16$,
and $\Psi_{\rm HM}=\Psi/4$. With the Pauli matrices $\sigma_x,\sigma_y,\sigma_z$, set
\begin{equation}\label{eq:ABC}
 \mathsf A=\frac1{\sqrt2}\begin{pmatrix}1&1\\ i&-i\end{pmatrix},\qquad
 \mathsf C=\frac1{\sqrt2}\begin{pmatrix}1&-1\\ i&i\end{pmatrix},\qquad
 \mathcal U=I\otimes\mathsf A\otimes I\otimes\mathsf A\otimes\mathsf C\otimes\sigma_z .
\end{equation}

\begin{theorem}\label{thm:change}
The supercurrent state \eqref{eq:G-state} and the Harvey-Moore hexacode state are related by
\begin{equation}\label{eq:change}
 |G\rangle=-\frac{i}{4}\,\mathcal U\,\Psi=-i\,\mathcal U\,\Psi_{\rm HM}.
\end{equation}
\end{theorem}

\begin{proof}
Write $H=2^{-1/2}\left(\begin{smallmatrix}1&1\\1&-1\end{smallmatrix}\right)$ and
$S=\mathrm{diag}(1,i)$, so that $\mathsf A=SH$ and $\mathsf C=SH\sigma_z$. For a word $x$,
the unchanged entries force $a=x_1$, $b=x_3$, $c=x_6$, and the three Hadamard factors leave
a sum over $t\in\F_2$. Directly from \eqref{eq:HMparam},
\[
 \langle x|\mathcal U\Psi\rangle
 =2^{-3/2}\,i^{|x|}(-1)^{\varrho(x)}\bigl(1+(-1)^{|x|+1}\bigr),\qquad
 \varrho=x_1x_2+x_3x_4+x_5x_6+x_1x_3+x_1x_6+x_3x_6 .
\]
The coefficient vanishes for even $|x|$. For odd $|x|$ one has
$i^{|x|}=i(-1)^{\sum_{j<k}x_jx_k}$, and in the Boolean polynomial ring
\[
 \varrho+\sum_{j<k}x_jx_k+Q=(x_2+x_4)\Bigl(1+\sum_{j=1}^6x_j\Bigr),
\]
which vanishes on odd-weight words. Hence
$\mathcal U\Psi=\tfrac{i}{\sqrt2}\sum_{|x|\ \mathrm{odd}}(-1)^{Q(x)}|x\rangle=4i|G\rangle$.
\end{proof}

The matrices $e^{i\pi/4}\mathsf A$, $e^{-i\pi/4}\mathsf C$ and $i\sigma_z$ lie in $SU(2)$, and
replacing the factors of $\mathcal U$ by them changes only an overall phase. These rotations
are implemented by the zero modes of the left-moving $\widehat{\su}(2)_1^{\oplus6}$ currents,
which act as symmetries of the full theory and preserve all operator products. Hence
\eqref{eq:change} identifies our $N=1$ structure with that of Harvey and Moore. The precise
form of $\mathcal U$ refers to the spin basis fixed above by the lowering operators; a
different sign convention for the $\su(2)$ generators of the $k$-th factor multiplies
$|x\rangle$ by $(-1)^{x_k}$ and changes the $k$-th factor of $\mathcal U$ by $\sigma_z$.
Thus \eqref{eq:change} gives the code-to-hexacode identification explicitly for the
split-$\Z_4$ realization.

The hexacode coordinates fixed by \cref{thm:change} are the ones in which the orbifold
involution of the next section is described.

\section{\texorpdfstring{The Enriques orbifold}{The Enriques orbifold}}\label{sec:enriques}

\Cref{tab:d2-spectra} gives $Z_{11}=12$ for $\cl{\mathrm F_1}{\mathrm M_1}$, so it is
neither a K3 nor a $T^4$ sigma model. Its code contains neither $(\w{2020})$ nor
$(\w{0202})$, so its only holomorphic currents are the $\mathfrak u(1)^6$ currents, and it
has no $N=4$ structure with an $\su(2)$ R-symmetry.

The spin theory $\cl{\mathrm F_1}{\mathrm M_1}$ has the following properties:
\begin{enumerate}[label=\textup{(\roman*)}]
\item It has $N=(2,2)$ supersymmetry at $c=6$, but no $N=(4,4)$ extension
by $\widehat{\su}(2)_1$ currents.
\item Its elliptic genus is $\phi_{0,1}=\tfrac12\,\mathcal E_{\rm K3}$, and its Witten index is
$12$.
\item Its $12$ Ramond ground states have $h=\bar h=1/4$ and the same fermion parity. Their
charges $(J_0,\bar J_0)=(\sqrt2\,p_{L,k},\sqrt2\,p_{R,k})$ are $(0,0)$ ten times and
$(1,-1)$, $(-1,1)$ once each.
\item For every code $\C$ in its $G_2$-orbit, $I=\C\cap\C_{\rm K3}$ has order $8$, so
$\Lam(\C)$ and $\Lam(\C_{\rm K3})$ share a sublattice of index two in both, and
$\cl{\mathrm F_1}{\mathrm M_1}$ is the orbifold of the GTVW model by the $\Z_2$ symmetry
$g$ that acts by $+1$ on the labels in $I$ and by $-1$ on $\C_{\rm K3}\setminus I$. The
symmetry $g$ acts by $-1$ on all $\widehat{\su}(2)_1$ root currents of the GTVW model, in both
chiralities, that is, as the rotation by $\pi$ about the Cartan direction in each of the
twelve $\su(2)$ factors. In particular it acts by $-1$ on the spectral-flow currents $J^\pm$
of the $N=4$ algebra.
\item Its Ramond ground states are $12$ of the $24$ Ramond ground states of the GTVW model;
the twisted sector contributes none.
\item The $J_0$ and $\bar J_0$ charges are integral on the untwisted sector, the labels in
$I$, and half-integral on the twisted sector, the labels in $\C\setminus I$, for every $k$.
\end{enumerate}

These properties are protected or algebraic, and by themselves they do not exclude a
non-geometric orbifold of the GTVW model with the same index data. We now show that the
involution $g$ of (iv) is induced by a free holomorphic involution of a K3 surface, so that
$\cl{\mathrm F_1}{\mathrm M_1}$ is an orbifold point of an Enriques sigma model.

The section has three parts. We first write the involution $g$ explicitly and
identify it with a hexacode element in the Harvey-Moore coordinates. We then compute its
action on the R-R charge lattice $\Gamma^{4,20}$, and use the Enriques period theorem to
realize it as a free holomorphic involution of a K3 surface, with explicit metric and
$B$-field at the rational point.

\subsection{\texorpdfstring{The code involution}{The code involution}}\label{sec:enr-inv}

Write $\C_{\rm E}=\langle\w{0011},\w{1302}\rangle$ for the
representative of $\cl{\mathrm F_1}{\mathrm M_1}$ in \cref{tab:d2-orbits}. In terms of the
Cartan zero modes $J_0^{(j)}$, $\bar J_0^{(j)}$ of the twelve $\widehat{\su}(2)_1$ factors,
whose eigenvalues on $V_{(x,y)}$ are $\sqrt2\,p_{L,j}$ and $\sqrt2\,p_{R,j}$, the symmetry of
(iv) is
\begin{equation}\label{eq:enr-g}
 g=\exp\Bigl(\frac{\pi i}2\sum_{j=1}^6\bigl(J^{(j)}_0+\bar J^{(j)}_0\bigr)\Bigr),\qquad
 gV_{(x,y)}=(-1)^{\sum_{j=1}^6x_j}\,V_{(x,y)} .
\end{equation}
Its invariant code is $I=\C_{\rm K3}\cap\C_{\rm E}=\langle\w{1313},\w{0022}\rangle$. The null
vector $\ell_0=(0;\tfrac12\mathbf1_6)$ has label $\w{0011}$, and
$\Lam(\C_{\rm E})=\Lam(I)\cup(\ell_0+\Lam(I))$. Together with the common Ramond shift
$\nu=\w{0002}$, this gives $\cl{\mathrm F_1}{\mathrm M_1}=\cl{\mathrm M_2}{\mathrm T}/\langle g\rangle$.

On the left-moving supercurrent, $g$ acts as $(i\sigma_z)^{\otimes6}$ in the spin basis, and
therefore fixes \eqref{eq:G-state}. Conjugating by the factors of $\mathcal U$ gives
\[
 \bigl(U_j^\dagger\,i\sigma_z\,U_j\bigr)_{j=1}^6
 =(i\sigma_z,i\sigma_x,i\sigma_z,i\sigma_x,-i\sigma_x,i\sigma_z).
\]
With the map $h(1)=i\sigma_y$, $h(\omega)=i\sigma_x$, $h(\bar\omega)=-i\sigma_z$ of
\cite[eq.~(2.15)]{HM20}, this is $h(\mathsf w)$ up to four central signs whose product is
$+1$, where
\begin{equation}\label{eq:enr-word}
 \mathsf w=(\bar\omega,\omega,\bar\omega,\omega,\omega,\bar\omega)
\end{equation}
is a hexacode word: it is $(x_1,x_2,x_3,\Phi(1),\Phi(\omega),\Phi(\bar\omega))$ with
$\Phi(y)=x_1y^2+x_2y+x_3$, as in \cite[eqs.~(2.27)-(2.28)]{HM20}. Hence, in the
Harvey-Moore coordinates, $g$ is the diagonal left-right action of the hexacode element
$h(\mathsf w)$.

\subsection{\texorpdfstring{The charge lattice and the Enriques period}{The charge lattice and the Enriques period}}\label{sec:enr-period}

Let $\Gamma=\Gamma^{4,20}$ be the integral R-R charge lattice
of the GTVW model in \cite[Sec.~5.2, eq.~(5.15)]{AGV}, with orthonormal coordinates
$E_{4(j-1)+a}=|a,j\rangle$ ($1\le a\le4$, $1\le j\le6$), metric
$\eta_\Gamma=\mathrm{diag}(1^4,(-1)^{20})$ and positive four-plane
$\Pi=\langle E_1,E_2,E_3,E_4\rangle_\R$ spanned by the spectral-flow generators. The four
basis matrices of a tetrad are proportional to $i\sigma_y,I,i\sigma_z,i\sigma_x$, and a
left-right element $(A,B)$ acts by $M\mapsto AMB^t$ \cite[App.~A]{AGV}. It follows from
\eqref{eq:enr-word} that $g$ acts diagonally, fixing the twelve axes
\begin{equation}\label{eq:enr-fixedaxes}
 E_1,E_4,E_5,E_7,E_9,E_{12},E_{13},E_{15},E_{17},E_{19},E_{21},E_{24}
\end{equation}
and negating the other twelve; this transformation preserves $\Gamma$. We write
$\mathrm U$ for the hyperbolic plane and $L(m)$ for the lattice $L$ with its form multiplied
by $m$.

\begin{proposition}\label{prop:enr-lattice}
The invariant and anti-invariant lattices of $g$ on $\Gamma$ are
\[
 \Gamma^g\simeq\Gamma^{-g}\simeq\mathrm U\oplus\mathrm U(2)\oplus E_8(-2),
\]
even 2-elementary of signature $(2,10)$ with discriminant group $(\Z/2)^{10}$ and $\delta=0$.
\end{proposition}

\paragraph{The Enriques period.} The vectors
\begin{equation}\label{eq:enr-ef}
 e_0=\sqrt2(E_1+E_7),\qquad
 \lambda=\tfrac1{\sqrt2}(E_1+E_5+E_9+E_{13}+E_{17}+E_{21}),\qquad
 f_0=e_0+\lambda
\end{equation}
lie in $\Gamma^g$ and satisfy $e_0^2=f_0^2=0$, $(e_0,f_0)=1$. The plane
$\mathrm U_0=\Z e_0\oplus\Z f_0$ is unimodular, so $\Gamma=\mathrm U_0\oplus L_{\rm K3}$ with
$L_{\rm K3}=\mathrm U_0^\perp\cap\Gamma\simeq H^2(X,\Z)$, and $\mathrm U_0$ plays the role of
$H^0\oplus H^4$ in the Mukai lattice. In this marking
\begin{equation}\label{eq:enr-H2fixed}
 L_{\rm K3}^g\simeq\mathrm U(2)\oplus E_8(-2),\qquad L_{\rm K3}^{-g}=\Gamma^{-g}.
\end{equation}
The $N=2$ structure of \cref{sec:k3} with $k=1$ selects the complex period and the limiting
K\"ahler direction
\begin{equation}\label{eq:enr-period}
 \Omega=E_2+iE_3,\qquad J_{\rm K}=E_4,
\end{equation}
with $g\Omega=-\Omega$ and $gJ_{\rm K}=J_{\rm K}$. The anti-invariant algebraic lattice is
\begin{equation}\label{eq:enr-noroots}
 \Gamma^{-g}\cap\Omega^\perp\simeq D_{10}(-2),
\end{equation}
whose shortest vectors have square $-4$; it contains no class of square $-2$.

\begin{theorem}\label{thm:enr-geometric}
The period \eqref{eq:enr-period}, in the marking \eqref{eq:enr-ef}, is the period of a K3
surface $X$ with a fixed-point-free holomorphic involution $\iota$ whose action on
$H^2(X,\Z)$ is $g$. Consequently $S=X/\langle\iota\rangle$ is an Enriques surface. Moreover
$T_X=\Gamma\cap\langle E_2,E_3\rangle_\R\simeq\mathrm{diag}(4,4)$, so $X$ has Picard number $20$
and $X\simeq\Kum(\mathsf E_i\times\mathsf E_i)$ with $\mathsf E_i=\mathbb C/(\Z+i\Z)$.
\end{theorem}

\begin{proof}
The invariant lattice \eqref{eq:enr-H2fixed}
is the Enriques invariant lattice, of Nikulin type $(10,10,0)$, with orthogonal complement
$\mathrm U\oplus\mathrm U(2)\oplus E_8(-2)$. The image of the period map for Enriques covers is
the corresponding type IV domain with the hyperplanes orthogonal to $(-2)$-vectors removed
\cite[Sec.~2, Thm.~2.1]{GH}. By \eqref{eq:enr-noroots}, $\Omega$ lies in this image.

Equivalently, the K3 period theorem gives a marked K3 surface with period $\Omega$. A
$(-2)$-class of $\mathrm{NS}(X)$ orthogonal to all of $L_{\rm K3}^g\subset\mathrm{NS}(X)$
would lie in $\Gamma^{-g}\cap\Omega^\perp$, which has no $(-2)$-vectors. Hence a generic
positive invariant class avoids every root hyperplane, and after changing the marking by
reflections and $\pm1$ it is ample. The isometry $g$ then preserves the Hodge structure and
the K\"ahler cone, and global Torelli realizes it as a holomorphic involution $\iota$. Its
invariant lattice is $\mathrm U(2)\oplus E_8(-2)$, the fixed-point-free case in Nikulin's
classification of non-symplectic involutions, so $X/\langle\iota\rangle$ is Enriques.

The period plane is rational, with integral lattice
$T_X=\Gamma\cap\langle E_2,E_3\rangle_\R=\Z\sqrt2(E_2+E_3)\oplus\Z\sqrt2(E_2-E_3)$, by the
anti-invariant version of \eqref{eq:enr-Lexplicit}. Its Gram matrix is $\mathrm{diag}(4,4)$,
so $\rho(X)=20$. The surface $\mathsf E_i\times\mathsf E_i$ has transcendental lattice
$\mathrm{diag}(2,2)$, and the Kummer construction multiplies it by two. The classification
of singular K3 surfaces by their transcendental lattices \cite[Sec.~3]{Schuett} gives
$X\simeq\Kum(\mathsf E_i\times\mathsf E_i)$.
\end{proof}

Shimada and Veniani classify the Enriques involutions of the singular K3 surface with
$T_X\simeq\langle4\rangle\oplus\langle4\rangle$ up to conjugacy in $\operatorname{Aut}(X)$
\cite[Table~3.1]{ShimadaVeniani20}. There are nine conjugacy classes. In three of them the
anti-invariant sublattice of $\operatorname{NS}(X)$ is $D_{10}(-2)$, denoted $D_{10}(2)$
with the positive-definite convention of their table. By \eqref{eq:enr-noroots}, the
involution arising from $\C_{\rm E}=\langle\w{0011},\w{1302}\rangle$ belongs to one of
these three classes. Distinguishing the three requires further information about the
lattice embedding.

\subsection{\texorpdfstring{Metric and $B$-field at the rational point}{Metric and B-field at the rational point}}\label{sec:enr-metric}

Set
\begin{equation}\label{eq:enr-B}
 B=-\tfrac1{\sqrt2}\bigl(5E_1+5E_7+E_5+E_9+E_{13}+E_{17}+E_{21}\bigr),\qquad
 \mathrm{Vol}=\tfrac14 .
\end{equation}
Then $B\perp e_0,f_0,E_2,E_3,E_4$, $B^2=-\tfrac52$, $gB=B$, and
\[
 \xi=f_0+B+\Bigl(\mathrm{Vol}-\frac{B^2}2\Bigr)e_0=\frac{E_1}{\sqrt2},\qquad \xi^2=2\,\mathrm{Vol},
\]
so the Mukai construction gives $\langle\xi,E_2,E_3,E_4\rangle_\R=\Pi$. The $(-2)$-classes of
$L_{\rm K3}$ orthogonal to $\Omega$ and $J_{\rm K}$ form $A_1^{16}$; their positive roots
$r$ satisfy $(B,r)=\tfrac12$, and $g$ permutes them in eight pairs without fixed points
(\cref{app:enriques}). Thus at the rational point sixteen disjoint $(-2)$-curves of $X$ are
collapsed with $B$-period $\tfrac12$, as in the Kummer orbifold. The involution $\iota$
pairs these curves and acts freely on the contracted surface, so the quotient contracts
eight disjoint $(-2)$-curves on $S$.

The integral-basis computations behind \cref{prop:enr-lattice} and \eqref{eq:enr-noroots},
and the enumeration of the collapsed roots, are given in \cref{app:enriques}.

\subsection{\texorpdfstring{The orbifold identification}{The orbifold identification}}\label{sec:enr-main}

\begin{theorem}[The Enriques orbifold]\label{thm:enr-orbifold}
In the marked four-plane description of K3 sigma models, the spin theory
$\cl{\mathrm F_1}{\mathrm M_1}$ is the orbifold of the GTVW K3 model
$\cl{\mathrm M_2}{\mathrm T}$ by the geometric lift of the fixed-point-free holomorphic
involution $\iota$ of \cref{thm:enr-geometric}. At the metric and $B$-field \eqref{eq:enr-B}
it is a rational point of the sigma model on the Enriques surface $X/\langle\iota\rangle$,
where $X\simeq\Kum(\mathsf E_i\times\mathsf E_i)$ and $\mathsf E_i=\mathbb C/(\Z+i\Z)$.
\end{theorem}

\begin{proof}
The proof has three steps.

\emph{Step 1: the code involution.} By property (iv) above, $I=\C_{\rm E}\cap\C_{\rm K3}$ has
index two in both codes, and $\Lam(\C_{\rm E})=\Lam(I)\cup(\ell_0+\Lam(I))$, with the common
Ramond shift $\nu=\w{0002}$. Hence $\cl{\mathrm F_1}{\mathrm M_1}$ is the orbifold of
$\cl{\mathrm M_2}{\mathrm T}$ by the involution $g$ of \eqref{eq:enr-g}. In the Harvey-Moore
coordinates, $g$ is the hexacode element $h(\mathsf w)$, with $\mathsf w$ given in
\eqref{eq:enr-word}.

\emph{Step 2: the geometric involution.} In the marking \eqref{eq:enr-ef}, the invariant
lattice of $g$ on $H^2(X,\Z)$ is $\mathrm U(2)\oplus E_8(-2)$ by \eqref{eq:enr-H2fixed}, and
the anti-invariant algebraic lattice is $D_{10}(-2)$ by \eqref{eq:enr-noroots}. The latter
contains no class of square $-2$, so the period \eqref{eq:enr-period} avoids the excluded root
hyperplanes. The Enriques period theorem then gives the free holomorphic involution $\iota$
with $\iota^*=g$ on $H^2(X,\Z)$ (\cref{thm:enr-geometric}).

\emph{Step 3: the two lifts at the rational point.}

We compare the two actions in the standard marked $N=(4,4)$ sigma-model correspondence
\cite{AM94,GHV}, identifying the geometric $N=(1,1)$ generators with $G,\bar G$ of
\cref{sec:susy-d2}. Let $\widehat\iota$ be the geometric lift acting on tangent fermions by
$d\iota$ and on Ramond charges by pullback. The metric contraction of the tangent fermion
with the derivative of the map defines the geometric $N=1$ supercurrent in each chirality.
It is invariant under $\iota$ along the invariant K\"ahler deformation of
\cref{app:enriques} and hence at the orbifold limit. Thus $\widehat\iota$ fixes $G,\bar G$.
The code action fixes them by \eqref{eq:G} and \eqref{eq:enr-g}.

The geometric action fixes the Cartan $R$-current associated with the K\"ahler form and
negates the two $R$-currents associated with $\operatorname{Re}\Omega$ and
$\operatorname{Im}\Omega$. Equation \eqref{eq:enr-g} gives the same action in each
chirality. Hence $u=\widehat\iota^{-1}g$ fixes the $R$-currents and the chosen $N=1$
generator on each side. Acting on this generator by the $R$-current zero modes recovers the
other three small $N=4$ supercurrents. By \cref{thm:enr-geometric} the two actions agree on
$H^2(X,\Z)$, and both fix $\mathrm U_0$ pointwise. Thus $u$ acts trivially on $\Gamma$ and in
particular on the spectral-flow states spanning $\Pi$. Faithfulness for symmetries
preserving the small $N=(4,4)$ algebra and spectral flow \cite[\S2.2]{GHV} gives $u=1$, that is, $g=\widehat\iota$. It
follows that $\cl{\mathrm F_1}{\mathrm M_1}$ is the Enriques orbifold at the metric and
$B$-field of \eqref{eq:enr-B}. The eight contracted curves on the quotient have $B$-period
$1/2$ modulo $\Z$.
\end{proof}

\section{\texorpdfstring{Higher-block gluings}{Higher-block gluings}}\label{sec:higher}

We now leave two blocks. \Cref{sec:graph} treats graph codes and a coupled family defined
for every $d$. \Cref{sec:d3} treats three blocks, where \cref{thm:matching} excludes
supersymmetry but superconformal subalgebras survive. \Cref{sec:graph-susy} gives
supersymmetric examples with four and six blocks.

\subsection{Graph codes and coupled gluings}\label{sec:graph}

Graph codes give free odd codes with a
simple characteristic vector. A coupled family, defined by an all-ones gluing matrix, gives
indecomposable theories whose odd gap grows with $d$.

For $B\in M_d(\Z_4)$ with $B+B^T=0\pmod4$, define
\begin{equation}\label{eq:Bgraph}
 \C_B=\{(a,Ba):a\in\Z_4^d\}.
\end{equation}
It is self-dual: $\beta$ vanishes on the graph and
$|\C_B|=4^d$. Writing $B_{ii}=2t_i$ with $t_i\in\F_2$ gives
\begin{equation}\label{eq:graph-parity}
 q(a,Ba)=2t\cdot a\pmod4,\qquad f(a,Ba)=t\cdot a\pmod2.
\end{equation}
Thus $\C_B$ is odd if and only if $t\ne0$. One may take
$w=(0,t)$, so that
\begin{equation}\label{eq:graph-shift}
 \kappa=(0;2t_1g,\ldots,2t_dg),\qquad \nu=(0,2t),
\end{equation}
and
\begin{equation}\label{eq:graph-Z}
 Z_{rs}=\frac1{|\eta_D|^{6d}}
 \sum_{a\in\Z_4^d}(-1)^{s t\cdot a}
 \prod_{i=1}^d\Theta_{a_i,\,(Ba)_i+2rt_i}.
\end{equation}
For symmetric $A\in M_d(\F_2)$, the choice $B=2A$ gives
\begin{equation}\label{eq:Agraph}
 \C_A=\{(a,2Aa):a\in\Z_4^d\},\qquad
 f(a,2Aa)=\sum_i A_{ii}a_i\pmod2.
\end{equation}
Indeed, $a^TAa\equiv\sum_iA_{ii}a_i\pmod2$.

\paragraph{A coupled family.}
Let $A=\mathbf1_d\mathbf1_d^T$ and
$\sigma(a)=\sum_i a_i\pmod2$. Then
\begin{equation}\label{eq:Cd}
 \C_d=\{(a,2\sigma(a)\mathbf1_d):a\in\Z_4^d\}.
\end{equation}
For $P=\ker\sigma\subset\Z_4^d$, its even part and neighbors are
\begin{equation}\label{eq:Cd-neighbors}
 \C_{d,0}=P\times0,\qquad
 \mathcal B_0=P\times\langle2\mathbf1_d\rangle,\qquad
 \mathcal B_1=\Z_4^d\times0.
\end{equation}
The characteristic shift is $\delta=(0;g,\ldots,g)$, with
$\eta(\delta,\delta)=0$.

\begin{proposition}\label{prop:coupled}
For $d\ge2$, the code $\C_d$ is indecomposable under the
block-monomial group generated by pair permutations,
pair exchanges, and simultaneous sign changes.
\end{proposition}

\begin{proof}
Suppose $\C_d$ split across a proper nonempty subset $I$
of the $d$ hyperbolic pairs. For $i\in I$, the word with
$a=e_i$ has $b=2\mathbf1_d$. Its restriction to $I$
would also belong to a product code. This restriction has
$a=e_i$ but vanishing second-half coordinates outside $I$,
contrary to \eqref{eq:Cd}. The stated group preserves
factorizations across partitions of pairs.
\end{proof}

\paragraph{Momentum minima.}
For one $A_3$ block set
\[
 u(T)=\sum_{x\in W_0}T^{|x|^2/2},\qquad
 v(T)=\sum_{x\in W_2}T^{|x|^2/2},\qquad
 w(T)=\sum_{x\in W_1}T^{|x|^2/2}
      =\sum_{x\in W_3}T^{|x|^2/2}.
\]
The first terms are
$u=1+12T+\cdots$, $v=6T^{1/2}+\cdots$, and
$w=4T^{3/8}+\cdots$. For $d=3$, set
\[
 E=(u+v)^3+12w^2(u+v),\qquad
 O=6w(u+v)^2+8w^3.
\]
The momentum series, separated according to $\sigma(a)$, are
\begin{equation}\label{eq:momentum-series}
 \begin{aligned}
 \Theta_{\mathrm{NS},0}&=u^3E,&
 \Theta_{\mathrm{NS},1}&=v^3O,\\
 \Theta_{\mathrm R,0}&=v^3E,&
 \Theta_{\mathrm R,1}&=u^3O.
 \end{aligned}
\end{equation}
The initial odd NS and Ramond terms are
\begin{equation}\label{eq:low-shells}
 \Theta_{\mathrm{NS},1}=5184T^{15/8}+\cdots,
 \qquad \Theta_{\mathrm R,0}+\Theta_{\mathrm R,1}
       =24T^{3/8}+\cdots.
\end{equation}
The first nonvacuum even NS term is $18T^{1/2}$.

\begin{proposition}\label{prop:odd-gap}
For the code \eqref{eq:Cd}, the minimum odd NS momentum
weight and its multiplicity are
\[
 \Delta_{\mathrm{odd}}=\frac d2+\frac38,
 \qquad N_{\mathrm{odd}}=8d\,6^d.
\]
If $d\ge2$, the corresponding spin lattice theory at the fixed
metric is not a product of one-pair self-dual theories with an odd factor.
\end{proposition}

\begin{proof}
An odd word has second-half label $2\mathbf1_d$.
Its minimum second-half norm contribution is $d/2$.
The first-half label has at least one odd coordinate,
contributing at least $3/8$. Equality requires exactly one
odd first-half coordinate, all others zero. There are $d$
choices of coordinate, two odd labels, four shortest vectors
in each odd coset, and $6^d$ shortest second-half vectors.
This gives $8d\,6^d$.

For a single pair, the self-dual codes are
$\langle10\rangle$, $\langle01\rangle$, $\langle12\rangle$,
$\langle21\rangle$, and $2\Z_4^2$. A cyclic generator has a
unit coordinate and, by isotropy, an even coordinate; the only
noncyclic possibility is $2\Z_4^2$. The two odd codes,
$\langle12\rangle$ and $\langle21\rangle$, have minimum odd
weight $7/8$. A product with an odd factor therefore has an
odd state of weight $7/8$, whereas $d/2+3/8>7/8$ for $d\ge2$.
\end{proof}

\begin{proposition}\label{prop:no-chiral-A}
A binary symmetric graph code \eqref{eq:Agraph} has no
NS states of weights $(3/2,0)$ or $(0,3/2)$.
\end{proposition}

\begin{proof}
For $x=y$, the labels satisfy $a=b=2Aa$, whence $a$
is even and therefore $a=0\pmod4$. For $x=-y$, the equality
$a=-2Aa$ gives the same conclusion. Thus $x\in R^d$,
so $h=|x|^2\in2\Z$ for momentum ground states.
Oscillator levels are integral, so neither chirality
contains an NS state of weight $3/2$.
\end{proof}

\subsection{Three hyperbolic pairs}\label{sec:d3}

At $d=3$ the theories have $c=\bar c=9$. By \cref{thm:matching}, none of them has an $N=1$
supercurrent for the full stress tensor. We summarize the classification, whose arguments and detailed enumeration are
in \cref{app:technical}, and then describe the chiral fields of weight $3/2$, which generate
superconformal subalgebras.

The block-monomial group $G_d$ is generated by permutations of
the $d$ hyperbolic pairs, exchanges $a_i\leftrightarrow b_i$,
and signs $(a_i,b_i)\mapsto(-a_i,-b_i)$. The group preserves both forms in \eqref{eq:forms},
and $|G_3|=3!\,2^3\,2^3=384$.

For $\C\subset\Z_4^6$, write
\begin{equation}\label{eq:UT}
 U=\C\bmod2,\qquad
 T=\{v\in\F_2^6:2v\in\C\}.
\end{equation}
On $\F_2^3\oplus\F_2^3$ put
$\bar q(a,b)=a\cdot b$ and let $\bar\beta$ be its polar form.

For $d=3$ there are $2831$ self-dual codes, of which $486$ are even and $2345$ are odd. Under
$G_3$ the odd codes form $74$ orbits: $41$ have type $\Z_4^3$ and $33$ are nonfree. Exactly
$46$ orbits are indecomposable across the three pairs. The residue description and the orbit
counts are derived in \cref{app:d3}. All orbit counts are taken under $G_3$, not under the
full T-duality group, and we do not determine which orbits give equivalent theories.

\paragraph{Chiral fields and superconformal subalgebras.}\label{sec:d3-chiral}
By \cref{thm:matching}, a weight-$(3/2,0)$ NS state of a three-block odd code is supported
on a single pair of blocks. Its labels come in pairs $\pm a$, so the chiral momenta on that
pair contain $P_+$ or $P_-$, in the notation of \cref{sec:susy-d2} applied to its six
bosons, and a sign change maps $P_+$ to $P_-$. These
fields generate an $N=2$ superconformal subalgebra with $c=6$ acting on the two blocks, with
the third block a spectator. The same holds for the right-movers on their own support. Every
three-block odd code with chiral fields of weight $3/2$ therefore contains superconformal
subalgebras, although none is supersymmetric for the full stress tensor. The two examples
below illustrate a free and a nonfree code.

\paragraph{A coupled free example.}
Consider
\begin{equation}\label{eq:ex-B}
 B=\begin{pmatrix}0&1&1\\3&0&1\\3&3&2\end{pmatrix},
 \qquad \C_B=\{(a,Ba):a\in\Z_4^3\}.
\end{equation}
It is odd with $f(a,Ba)=a_3\pmod2$.
The matrix $B$ has nonzero entries across every nontrivial
partition of the three blocks, so $\C_B$ is indecomposable.
The chiral NS labels of weight $3/2$ are
\[
\begin{array}{c|c|c}
 \text{chirality}&a&\text{support}\\\hline
 \text{left},\ Ba=a&101,\ 303&\{1,3\}\\
 \text{right},\ Ba=-a&013,\ 031&\{2,3\}
\end{array}
\]
These are precisely the solutions of $Ba=\pm a$ with
two odd coordinates and one zero. Each odd label has four
shortest representatives in $W_a$, giving
$2\cdot4^2=32$ chiral NS states of weight $3/2$ per side.
Theorem~\ref{thm:matching} excludes an $N=1$ supercurrent
for the full stress tensor.

\paragraph{A nonfree gluing.}
Let $\C_*\subset\Z_4^6$ be generated by
\begin{equation}\label{eq:star-generators}
 \begin{aligned}
 g_1&=(011;011),&g_2&=(101;103),\\
 t_1&=(000;222),&t_2&=(002;002).
 \end{aligned}
\end{equation}
The semicolon separates the two copies of $\Z_4^3$.

\begin{proposition}\label{prop:nonfree}
The code $\C_*$ is odd, self-dual, indecomposable, and of
type $\Z_4^2\oplus\Z_2^2$. Its left- and right-chiral
NS subspaces of weight $3/2$ each have dimension $64$. The corresponding
spin theory is not equivalent to any free-code theory in
the fixed three-block family, and it has no supercurrent
for the full stress tensor.
\end{proposition}

\begin{proof}
The residues of $g_1,g_2$ are linearly independent.
After division by two, the vectors
$2g_1,2g_2,t_1,t_2$ are linearly independent over $\F_2$.
The generator pairings all vanish modulo four, so the
resulting isotropic code has order $4^2 2^2=64$ and is
self-dual. Direct evaluation of $q/2$ on the generators
gives
\begin{equation}\label{eq:star-f}
 f(a,b)=a_2\pmod2.
\end{equation}
Thus one may take
\[
 \kappa=(0,0,0;0,2g,0),\qquad \nu=(000;020).
\]
The torsion subgroup is
\begin{equation}\label{eq:star-torsion}
 \C_*\cap2M_3=
 \{(2s;2s+2\varepsilon\mathbf1_3):
       s\in\F_2^3,\ \varepsilon\in\F_2\}.
\end{equation}
The word $t_1$ belongs to $\C_*$, but none of its
one-pair restrictions does. Thus $\C_*$ is indecomposable.

The chiral NS label equations give
\begin{equation}\label{eq:star-chiral}
 \begin{array}{c|c|c}
 \text{chirality}&a&\text{support}\\\hline
 \text{left}&011,013,031,033&\{2,3\}\\
 \text{right}&110,130,310,330&\{1,2\}
 \end{array}
\end{equation}
Each listed $a$ has two odd coordinates. For each of its
four labels there are $4^2$ minimal momentum representatives,
so each chiral subspace has dimension $64$.

An even code has no chiral NS state of weight $3/2$.
For an odd code, Theorem~\ref{thm:matching} restricts
the supports to at most one pair of blocks when $d=3$.
On that pair, the four possible odd labels are
$(1,1),(1,3),(3,1),(3,3)$, grouped into two opposite pairs.
If both opposite pairs occurred, their difference would
produce $(2e_j,2e_j)\in\C$ for one of the two coordinates
$j$. For a free self-dual code,
\cref{app:d3} gives
$\C\cap2M_3=2U$, so $(e_j,e_j)\in U$.
This contradicts total singularity, since
$\bar q(e_j,e_j)=1$. The right-moving argument is identical,
with $(a,-a)$ in place of $(a,a)$. Thus a free code has at
most two such labels and at most $2\cdot4^2=32$
chiral NS states of weight $3/2$ in either chirality.
The chiral NS multiplicity $64$ distinguishes $\C_*$ from
all free self-dual codes at the fixed metric.
The absence of a full supercurrent follows from
Theorem~\ref{thm:matching}.
\end{proof}

For $\C_*$, the spin-sector sums are
\[
 Z_{rs}=\frac1{|\eta_D|^{18}}
 \sum_{(a,b)\in\C_*}(-1)^{s a_2}
 \prod_{i=1}^3\Theta_{a_i,\,b_i+2r(e_2)_i}.
\]
Their modular transformations and even neighbors are given by
\eqref{eq:modular} and \eqref{eq:neighbours}, respectively.

\subsection{Supersymmetry in four and six blocks}\label{sec:graph-susy}
Both examples below use the graph code \eqref{eq:Bgraph}. Set
\[
 D=\begin{pmatrix}0&1\\-1&2\end{pmatrix},\qquad
 K=\begin{pmatrix}1&-1\\-1&1\end{pmatrix}
 \qquad\text{over }\Z_4.
\]
For $\C_B=\{(a,Ba):a\in\Z_4^d\}$, \cref{thm:matching} identifies the left and right
weight-$3/2$ supports with the supports of the vectors $a=e_i\pm e_j$, $i<j$, satisfying
$Ba=a$ and $Ba=-a$, respectively. Here $e_i$ is the $i$th standard basis vector, and we
suppress the common sign of $a$.

\begin{proposition}\label{prop:B4}
For
\[
 B_4=\begin{pmatrix}D&K\\-K&D\end{pmatrix},
\]
the theory of $\C_{B_4}$ has $N=(2,2)$ supersymmetry at $c=\bar c=12$. At the standard
positive form it is inequivalent to any tensor product of theories from smaller members of
the same $A_3$ gluing family.
\end{proposition}

\begin{proof}
The matrix satisfies $B_4+B_4^t=0$ over $\Z_4$, and \eqref{eq:graph-parity} gives
$f(a,B_4a)=a_2+a_4\pmod 2$. Multiplication of the twelve vectors $e_i\pm e_j$ gives
\[
\begin{array}{c|l}
 B_4a=a & e_1+e_2,\ e_3+e_4\\
 B_4a=-a & e_1+e_4,\ e_2-e_3 .
\end{array}
\]
Both support sets are perfect matchings, so \cref{thm:coverage} applies.

Write $b=B_4a$ and reduce modulo two. With $\mathbf1=(1,1,1,1)^t$ we have
\[
 \bar b=\bar a+\bigl(\textstyle\sum_i\bar a_i\bigr)\mathbf1 .
\]
For $\bar a\ne0$, the word $(a,b)$ therefore has at least four odd entries. Each
contributes at least $3/8$ to $\Delta=h+\bar h$. If $a=2u\ne0$, then $b=2B_4u\ne0$, since
$B_4$ is invertible modulo two. In this case each half of the word contains a label $2$,
contributing at least $1/2$. The zero word has no nonvacuum state below $\Delta=1$. Thus
every nonvacuum NS state has $\Delta\ge1$. An odd word has $\bar a\ne0$, and $a=e_1+e_2$
attains the bound $3/2$. The odd NS gap is therefore exactly $3/2$.

A chiral momentum of weight one would require a word $(2e_j,2e_j)$ in either chirality. The
$j$th entry of $B_4(2e_j)$ vanishes since the diagonal of $B_4$ is even. Hence the
weight-one current algebra is abelian on both sides. Every one-block theory has a nonvacuum
NS state below $1$, which excludes any product having a one-block factor. In a product of
two two-block theories at least one factor must be odd. By \cref{tab:d2-spectra}, the only
odd two-block theory with odd NS gap at least $3/2$ is $\cl{\mathrm M_2}{\mathrm T}$. Its
nonabelian weight-one currents would survive in the product. This excludes the remaining
factorization.
\end{proof}

\begin{example}\label{ex:B6}
For
\[
 B_6=\begin{pmatrix}D&K&0\\-K&D&K\\0&-K&D\end{pmatrix},
\]
the theory of $\C_{B_6}$ has a left-moving $N=2$ structure for the full left stress tensor
at $c=18$. There is no NS field of weights $(0,3/2)$.

Indeed, $B_6+B_6^t=0$ over $\Z_4$, and \eqref{eq:graph-parity} gives
$f(a,B_6a)=a_2+a_4+a_6\pmod2$. For $a=e_i\pm e_j$ set $s_m=\bar a_{2m-1}+\bar a_{2m}$ in
$\F_2$, $1\le m\le3$. Reducing either $B_6a=a$ or $B_6a=-a$ modulo two gives
\[
 s_1+s_2=0,\qquad s_1+s_2+s_3=0,\qquad s_2+s_3=0 .
\]
Thus $s_1=s_2=s_3=0$, and the support of $a$ lies in one of the three displayed coordinate
pairs. Up to sign its two entries are $(1,\epsilon)$, with $\epsilon=\pm1$. The off-diagonal
block $K$ forces $1-\epsilon=0\pmod4$, so $\epsilon=1$. Since $D(1,1)^t=(1,1)^t$, the three
pairs all occur on the left and none occurs on the right. The claim follows from
\cref{thm:matching} and \cref{thm:coverage}.
\end{example}

\section{Discussion}\label{sec:disc}

We have shown that the fermionic structure of an $A_3$ gluing theory is encoded in its code.
An odd self-dual code determines the fermion parity, the Ramond sector and the four
spin-structure partition functions. Each odd code sits on an edge of the $\Z_2$ web, between
two even codes related by gauging a non-anomalous $\Z_2$. In either chirality the
weight-$3/2$ supports form a matching, and a supercurrent for the full chiral stress tensor
exists precisely when this matching covers all blocks. At $d=2$
this condition singles out two theories. One is the GTVW K3 model, whose supercurrent is the
Harvey-Moore hexacode state up to a local Clifford rotation. The other is an orbifold point
of an Enriques sigma model. We close with two open questions.

The involution relating the K3 and Enriques models acts as a hexacode element in the Harvey-Moore coordinates. Other hexacode elements define
further $\Z_2$ orbifolds of the GTVW model. Those preserving $N=(4,4)$ and spectral flow lie
in the symmetry groups classified in \cite{GHV}, whereas the Enriques involution acts by $-1$
on the spectral-flow currents. It would be interesting to classify the orbifolds of the GTVW
model by hexacode elements, to identify their geometric interpretations, and to compare the
result with the $\Z_2$ web of \cref{fig:web}.

\Cref{thm:coverage} reduces the classification of supersymmetric gluings to a finite
problem in each even number of blocks. The four-block example in \cref{sec:graph-susy} has
different left and right matchings and is inequivalent to a product of smaller theories in
this family. The six-block example has a perfect matching in only one chirality. It remains
to classify the supersymmetric four-block codes up to $G_4$ and to determine which of the
resulting $N=2$ structures extend to small $N=4$ with spectral flow.

\acknowledgments
This research is partially supported by an NSERC Discovery Grant.

\appendix
\crefalias{section}{appendix}\crefalias{subsection}{subappendix}

\section{Counting and classification arguments}\label{app:technical}

This appendix collects the counting and classification arguments used in the main text.

\subsection{Number of odd codes}\label{prop:count}
The number of odd codes grows quickly with $d$. The count follows from reduction modulo two,
as in the bosonic case \cite{A3math}.

Let $\C=\C^\perp\subset M_d$ and $r=\dim U$, where $U=\C\bmod2$. Then $U$ is totally
singular for $\bar q(a,b)=a\cdot b$, the subgroup $\{v:2v\in\C\}$ is $U^\perp$, and
$\C\simeq\Z_4^r\oplus\Z_2^{2d-2r}$ with $0\le r\le d$. Over each totally singular
$r$-space there are $2^{r(r+1)/2}$ self-dual codes, of which $2^{r(r-1)/2}$ are even.
Consequently the numbers of self-dual, even and odd codes are
\[
 N_{\rm sd}(d)=\sum_{r=0}^d n_r(d)\,2^{r(r+1)/2},\qquad
 N_{\rm ev}(d)=\sum_{r=0}^d n_r(d)\,2^{r(r-1)/2},\qquad
 N_{\rm odd}=N_{\rm sd}-N_{\rm ev},
\]
where
$n_r(d)=\big[\begin{smallmatrix}d\\ r\end{smallmatrix}\big]_2\prod_{i=1}^r(2^{d-i}+1)$
is the number of totally singular $r$-spaces of the split quadratic space $\F_2^{2d}$
\cite{Taylor92}. Equivalently,
\begin{equation}\label{eq:Nodd}
 N_{\rm odd}(d)=\sum_{r=1}^d n_r(d)\,2^{r(r-1)/2}\,(2^r-1).
\end{equation}

\begin{table}[ht]
\centering
\begin{tabular}{c|l|rrr}
\toprule
$d$ & $(n_0,\ldots,n_d)$ & self-dual & even & odd\\\midrule
1 & $(1,2)$ & 5 & 3 & 2\\
2 & $(1,9,6)$ & 67 & 22 & 45\\
3 & $(1,35,105,30)$ & 2831 & 486 & 2345\\

\bottomrule
\end{tabular}
\caption{Numbers of split self-dual codes in $M_d$ (\cref{prop:count}).}
\label{tab:counts}
\end{table}
\paragraph{Proof.}
The argument is that of \cite[Prop.~4.2]{A3math} for $d=2$; the case $d=3$ is written out in
\cref{app:d3}. For $U=\C\bmod2$ and $T=\{v\in\F_2^{2d}:2v\in\C\}$, self-orthogonality
gives $\bar q|_U=0$ and $T\subset U^\perp$. The identity $|U||T|=|\C|=4^d$ gives
$T=U^\perp$. Hence $\C\simeq\Z_4^r\oplus\Z_2^{2d-2r}$ with $r=\dim U$. Choose binary
representatives $u_1,\ldots,u_r$ of a basis of $U$. Every lift is generated by $2U^\perp$
and $g_i=u_i+2v_i$. The classes of $v_i$ modulo $U^\perp$ are determined by
$M_{ij}=\bar\beta(v_i,u_j)$. Orthogonality requires
\[
 M_{ij}+M_{ji}=\frac{\beta(u_i,u_j)}2\pmod2\quad(i\ne j),
\]
where the numerator is evaluated on the chosen integral representatives. Self-pairing
imposes no additional condition, since $\beta(g_i,g_i)=2q(u_i)=0\pmod4$. Thus the diagonal
and upper triangle are free, giving $2^{r(r+1)/2}$ self-dual lifts. Furthermore,
$q(g_i)=q(u_i)+2M_{ii}\pmod4$. Evenness fixes $M_{ii}=q(u_i)/2\pmod2$, leaving
$2^{r(r-1)/2}$ even lifts. This gives \eqref{eq:Nodd}, with the values
$2,45,2345,382185$ for $d=1,2,3,4$.

\paragraph{Singular subspaces.}
The split quadratic space $\F_2^{2m}$ has
\[
 S_m=2^m+(2^m-1)2^{m-1}-1=(2^m-1)(2^{m-1}+1)
\]
nonzero singular vectors. If $U$ is totally singular of dimension $r$, then $U^\perp/U$ is
split of dimension $2(d-r)$. Indeed, a singular vector $u\ne0$ has a singular hyperbolic
partner: choose $v$ with $\bar\beta(u,v)=1$ and replace it by $v+\bar q(v)u$. Iterate this
construction. Counting inclusions of singular subspaces of dimensions $r$ and $r+1$ gives
\[
 n_{r+1}(d)(2^{r+1}-1)=n_r(d)S_{d-r}.
\]
Since $n_0(d)=1$, this yields
\[
 n_r(d)=\begin{bmatrix}d\\r\end{bmatrix}_{\!2}
          \prod_{i=1}^r(2^{d-i}+1),\qquad 0\le r\le d.
\]

\subsection{Three pairs}\label{app:d3}
\begin{proposition}\label{prop:residue}
If $\C=\C^\perp\subset\Z_4^6$ and $r=\dim U$, then
$U$ is totally singular, $T=U^\perp$ for $\bar\beta$, and
\begin{equation}\label{eq:group-type}
 \C\simeq\Z_4^r\oplus\Z_2^{6-2r},\qquad 0\le r\le3.
\end{equation}
For each totally singular $r$-space $U$, there are
$2^{r(r+1)/2}$ self-dual lifts, of which $2^{r(r-1)/2}$
are even. Thus $2831$ codes are self-dual, $486$ are even,
and $2345$ are odd.
\end{proposition}

\begin{proposition}\label{prop:orbits}
Under $G_3$, the $2345$ odd self-dual codes form $74$ orbits.
Of these, $41$ have type $\Z_4^3$, while $33$ are nonfree.
Exactly $46$ orbits are indecomposable across the three pairs.
The refined counts are
\[
\begin{array}{c|c|r|r|r|r}
 r&\text{group type}&\#U&\text{even}&\text{odd}&\text{odd orbits}\\\hline
 0&\Z_2^6&1&1&0&0\\
 1&\Z_4\oplus\Z_2^4&35&35&35&5\\
 2&\Z_4^2\oplus\Z_2^2&105&210&630&28\\
 3&\Z_4^3&30&240&1680&41
\end{array}
\]
The free odd orbits are all realized by
graph codes (see the last paragraph of this appendix).
\end{proposition}

\paragraph{Residues and lifts.}
Self-orthogonality implies $2q(c)=0\pmod4$, so
$\bar q|_U=0$. If $2v\in\C$, pairing with a lift of
$u\in U$ gives $\bar\beta(v,u)=0$. Thus $T\subset U^\perp$.
The equality $|\C|=|U||T|=64$ implies
$\dim T=6-r=\dim U^\perp$, hence $T=U^\perp$.
As $2\C\subset\C$, one also has $U\subset T$, giving $r\le3$.
The doubling map identifies $2\C$ with $U$; the elementary
divisor decomposition of $\C$ is therefore \eqref{eq:group-type}.

Choose a basis $u_1,\ldots,u_r$ of $U$ with entries in
$\{0,1\}$, viewed as vectors over $\Z_4$. Every lift is
generated by $2U^\perp$ and
\[
 g_i=u_i+2v_i,\qquad v_i\in\F_2^6.
\]
The replacement $v_i\mapsto v_i+t$, $t\in U^\perp$,
does not change the subgroup. Since
$\F_2^6/U^\perp\simeq U^*$ under $\bar\beta$, the choices
of lifts are recorded by
\[
 M_{ij}=\bar\beta(v_i,u_j)\in\F_2.
\]
For $i\ne j$, isotropy is equivalent to
\begin{equation}\label{eq:M-condition}
 M_{ij}+M_{ji}=\frac{\beta(u_i,u_j)}2\pmod2.
\end{equation}
The numerator on the right is even because $U$ is totally singular.
The self-pairing $\beta(g_i,g_i)=2q(u_i)=0\pmod4$
does not depend on $v_i$. The diagonal and strictly upper
triangular entries of $M$ are therefore free, giving
$2^{r(r+1)/2}$ isotropic lifts. Each has residue $U$,
order $2^r2^{6-r}=64$, and is self-dual.

Furthermore,
\[
 q(g_i)=q(u_i)+2M_{ii}\pmod4,
 \qquad q(2v)=0\pmod4.
\]
Evenness fixes every diagonal entry as
$M_{ii}=q(u_i)/2\pmod2$, leaving
$2^{r(r-1)/2}$ possibilities.

The numbers of totally singular $r$-spaces, for
$r=0,1,2,3$, are
\begin{equation}\label{eq:singular-counts}
 (n_0,n_1,n_2,n_3)=(1,35,105,30).
\end{equation}
Indeed, $a\cdot b=0$ has $8+7\cdot4=36$ solutions in
$\F_2^3\oplus\F_2^3$, including zero; hence $n_1=35$.
For a singular line $\ell$, the quotient
$\ell^\perp/\ell$ is split of dimension four and has
nine singular lines. Each singular plane contains three
lines, so $n_2=35\cdot9/3=105$. The quotient by a
singular plane is hyperbolic of dimension two and has
two singular lines. Each singular three-space contains
seven planes, giving $n_3=105\cdot2/7=30$.
These quotients remain split: given singular $u\ne0$,
choose $v$ with $\bar\beta(u,v)=1$ and replace it by
$v+\bar q(v)u$ to obtain a singular hyperbolic partner.
Iterating splits off hyperbolic planes.
Finally,
\[
 \sum_{r=0}^3 n_r2^{r(r+1)/2}=2831,
 \qquad \sum_{r=0}^3 n_r2^{r(r-1)/2}=486.
\]
Subtracting yields $2345$ odd codes.

\paragraph{Orbit counts.}
Enumerate the singular subspaces $U$ and the matrices $M$
satisfying \eqref{eq:M-condition}, as above. For each $U$, the diagonal
choices give precisely the odd lifts after removal of the
unique even diagonal choice for each fixed off-diagonal part.
The Burnside fixed-code sums, evaluated on this explicit
parametrization, are
\[
 \left(\sum_{g\in G_3}|\operatorname{Fix}_r(g)|\right)_{r=1,2,3}
 =(1920,10752,15744),
\]
where $\operatorname{Fix}_r(g)$ consists of the odd codes of
residue dimension $r$ fixed by $g$. Division by $384$
gives the orbit counts $5,28,41$.

A code splits across $I\sqcup I^c$ precisely when its
coordinate projection onto $I$, extended by zero on $I^c$,
lies in the code for every codeword. For three pairs,
checking the three singleton subsets $I$ suffices.
This leaves $46$ indecomposable orbits.

\paragraph{Free graph subfamilies for three pairs (\cref{sec:d3}).}
For $d=3$, the skew matrices $B+B^T=0\pmod4$ have
three diagonal entries in $\{0,2\}$ and three arbitrary
entries above the diagonal. Thus there are $2^3 4^3=512$
free graph codes, of which $7\cdot4^3=448$ are odd.
These graphs meet all $41$ free odd orbits of
\cref{sec:d3}. Their chiral NS multiplicities
at weight $3/2$ are
\[
\begin{array}{c|c|r|r}
 \text{left}&\text{right}&\text{labeled graphs}&\text{orbits}\\\hline
 0&0&352&36\\
 32&32&96&5
\end{array}
\]

For the binary symmetric subfamily $B=2A$ there are
$2^6=64$ matrices, of which $56$ have nonzero diagonal.
They form $16$ classes under $G_3$, with eight classes
having connected off-diagonal graphs. Indeed, a nonempty
set of pair exchanges destroys the surjectivity of the first
projection of $\C_A$; pair signs leave $2A$ unchanged.
Thus equivalence within this subfamily is simultaneous
permutation of rows and columns of $A$. The four unlooped
graph types on three vertices contribute $3,5,5,3$ nonzero
diagonal patterns modulo automorphisms.

\section{The Enriques realization}\label{app:enriques}

We use the notation of \cref{sec:enriques}. This appendix contains the integral-basis
computations of \cref{sec:enr-period} and the enumeration of the collapsed roots. The proof of
\cref{thm:enr-geometric} is given in the main text. The computations use the integral basis
of $\Gamma$ in \cite[eq.~(5.15)]{AGV}.

\paragraph{Proof of \cref{prop:enr-lattice}.} Let $f_1,\ldots,f_{12}$ denote the axes
\eqref{eq:enr-fixedaxes} in the displayed order; $f_1,f_2$ have norm $+1$ and the others
norm $-1$. Set
\[
 D_{2,10}=\Bigl\{\sum_{j=1}^{12}n_jf_j:\ n_j\in\Z,\ \sum_jn_j\equiv0\pmod2\Bigr\},
\]
$\mathbf a=f_1+f_3+f_5+f_7+f_9+f_{11}$ and $\mathbf b=f_2+f_4+f_6+f_8+f_{10}+f_{12}$.
Eliminating the negated coordinates from the basis of \cite[eq.~(5.15)]{AGV} gives
\begin{equation}\label{eq:enr-Lexplicit}
 \Gamma^g=\sqrt2\,D_{2,10}+\Z\,\frac{\mathbf a}{\sqrt2}+\Z\,\frac{\mathbf b}{\sqrt2},
\end{equation}
with basis
\begin{equation}\label{eq:enr-Lbasis}
 2\sqrt2 f_1,\qquad \sqrt2(f_1+f_j)\ (2\le j\le10),\qquad
 \frac{\mathbf a}{\sqrt2},\qquad\frac{\mathbf b}{\sqrt2}.
\end{equation}
The anti-invariant lattice has the same description, with $\mathbf a,\mathbf b$ replaced by
\[
 \mathbf a_-=E_2+E_8+E_{10}+E_{16}+E_{20}+E_{22},\qquad
 \mathbf b_-=E_3+E_6+E_{11}+E_{14}+E_{18}+E_{23};
\]
each contains exactly one positive axis, and reordering the negative axes gives the form
\eqref{eq:enr-Lexplicit}.

The lattice $\sqrt2D_{2,10}$ has determinant $2^{14}$, and adjoining the two half-vectors
gives index four, hence determinant $2^{10}$. The lattice is even, since
$\mathbf a^2=\mathbf b^2=-4$, $(\mathbf a,\mathbf b)=0$ and all pairings are integral. Its dual
consists of the vectors $u/\sqrt2$ with $u$ integral in every coordinate or half-integral in
every coordinate, subject to $(u,\mathbf a),(u,\mathbf b)\in2\Z$. These conditions imply
$2(\Gamma^g)^*\subset\Gamma^g$, so the discriminant group is $(\Z/2)^{10}$. They also imply
$(u,u)/2\in\Z$: for integral $u$ the coordinate sum is even, and for
$u=k+\tfrac12\mathbf1$,
\[
 (u,u)=\sum_j\eta_jk_j(k_j+1)+\frac{2-10}4
\]
is even. Hence $\delta=0$. Nikulin's classification of indefinite even 2-elementary lattices
\cite[Thm.~3.6.2]{Nik} identifies the lattice, of invariants $(r,a,\delta)=(12,10,0)$ and
signature $(2,10)$, with $\mathrm U\oplus\mathrm U(2)\oplus E_8(-2)$. The same argument
applies to $\Gamma^{-g}$. \qed

\paragraph{The marking.} By \eqref{eq:enr-Lbasis}, $e_0=\sqrt2(f_1+f_4)$ and
$\lambda=\mathbf a/\sqrt2$ lie in $\Gamma^g$. Since $\mathrm U_0\subset\Gamma^g$ is
unimodular, $\Gamma^g=\mathrm U_0\oplus L_{\rm K3}^g$, and $L_{\rm K3}^g$ is even
2-elementary of signature $(1,9)$ with the same discriminant form as $\Gamma^g$; the
classification gives $L_{\rm K3}^g\simeq\mathrm U(2)\oplus E_8(-2)$. Since
$\mathrm U_0\subset\Gamma^g$, one has $\Gamma^{-g}\subset\mathrm U_0^\perp$, which gives
\eqref{eq:enr-H2fixed}. Both $\Omega$ and $J_{\rm K}$ lie in $\mathrm U_0^\perp\otimes\mathbb C$.

For \eqref{eq:enr-noroots}, note that $\mathbf a_-$ contains $E_2$ and $\mathbf b_-$
contains $E_3$. Setting these two coordinates equal to zero forces both half-vector
coefficients to be even, leaving $\sqrt2$ times the even-sum integral lattice on the ten
negative coordinates, that is $D_{10}(-2)$.

\paragraph{The collapsed curves.} Put $\Sigma=\langle E_2,E_3,E_4\rangle_\R$ and consider
the four sets
\begin{equation}\label{eq:enr-quadruples}
 \{9,15,20,22\},\quad\{10,16,19,21\},\quad\{11,13,18,24\},\quad\{12,14,17,23\}.
\end{equation}
Each such set $\mathcal Q$ contains exactly one index $s(\mathcal Q)\in\{9,13,17,21\}$. The
roots of $L_{\rm K3}\cap\Sigma^\perp$ are
\begin{equation}\label{eq:enr-roots}
 r_{\mathcal Q,\varepsilon}=\frac1{\sqrt2}\Bigl(\varepsilon_{s(\mathcal Q)}(E_1+E_7)
 +\sum_{j\in\mathcal Q}\varepsilon_jE_j\Bigr),\qquad
 \varepsilon_j\in\{\pm1\},\quad\prod_{j\in\mathcal Q}\varepsilon_j=1 .
\end{equation}
There are eight for each $\mathcal Q$, thirty-two in total, and distinct roots other than
opposites are orthogonal, so they form $A_1^{16}$. For completeness, write a root as
$r=\sum_jm_jE_j/\sqrt8$ in the basis of \cite[eq.~(5.15)]{AGV}. The conditions defining
$L_{\rm K3}\cap\Sigma^\perp$ give $m_2=m_3=m_4=0$, $m_7=m_1$ and
$m_1=m_5+m_9+m_{13}+m_{17}+m_{21}$. All $m_j$ are even, and $r^2=-2$ reduces to
$\sum_{5\le j\le24,\,j\ne7}m_j^2=16$. Thus either one remaining coordinate is $\pm4$ or four
are $\pm2$. The first possibility fails the integral-lattice congruences; in the second,
the congruences give exactly the supports \eqref{eq:enr-quadruples} with the sign condition
of \eqref{eq:enr-roots}.

Choose the sixteen positive roots by $\varepsilon_{s(\mathcal Q)}=1$. The involution fixes
$E_1+E_7$ and $E_{s(\mathcal Q)}$ and negates exactly two of the other three axes in each
$\mathcal Q$, so it pairs the positive roots without fixed points. Furthermore
$(B,r_{\mathcal Q,\varepsilon})=\varepsilon_{s(\mathcal Q)}/2$. The class
$J_\epsilon=J_{\rm K}-\epsilon\sum_{r>0}r$ is invariant with $(J_\epsilon,r)=2\epsilon>0$ for
all positive roots; for small $\epsilon>0$ it is K\"ahler in a suitable chamber, and
$\epsilon\to0$ collapses the sixteen disjoint $(-2)$-curves. The half-integral $B$-periods
keep the CFT nonsingular, as for the Kummer orbifold.

\end{document}